\documentclass[aps,prd,reprint,twocolumn,preprintnumbers,floatfix,nofootinbib]{revtex4-1}

\usepackage{booktabs}
\usepackage[english]{babel}
\usepackage{amsmath,amssymb,amsbsy,amstext, amsthm, simplewick}
\usepackage{hyperref}
\usepackage{graphicx}
\usepackage{amsfonts}
\usepackage{amssymb}
\usepackage[small]{caption}
\usepackage{upgreek}
\usepackage{framed}
\usepackage{enumitem}

\usepackage{booktabs}
\usepackage[english]{babel}
\usepackage{amsmath,amssymb,amsbsy,amstext, amsthm, simplewick}
\usepackage{wrapfig}
\usepackage{hyperref}
\usepackage{graphicx}
\usepackage{amsfonts}
\usepackage{amssymb}
\usepackage{subfig}
\usepackage{upgreek}
 \usepackage{exscale,relsize}
 \usepackage[makeroom]{cancel}
\usepackage{soul}
\usepackage{bbold}
\usepackage{lipsum}
\usepackage{mdframed}
\usepackage{mathtools}
\usepackage[dvipsnames]{xcolor}
\usepackage{tikz}
\usepackage{tikz-cd}
\usepackage[export]{adjustbox}
\usepackage{dsfont}

 \newcommand{\circled}[2][]{%
  \tikz[baseline=(char.base)]{%
    \node[shape = circle, draw, inner sep = 1pt]
    (char) {\phantom{\ifblank{#1}{#2}{#1}}};%
    \node at (char.center) {\makebox[0pt][c]{#2}};}}
\robustify{\circled}

\newcommand*\diff{\mathop{}\!\mathrm{d}}

\usepackage{colortbl}
\definecolor{lightgreen}{cmyk}{0.2, 0, 0.2, 0.2}
\definecolor{lightgray}{cmyk}{0.1,0.2,0,0.1}
\definecolor{lightgray2}{cmyk}{0.1,0.1,0,0.1}

\makeatletter
\newlength{\apb@width}
\newcommand{\autoparbox}[2][c]{\settowidth{\apb@width}{#2}\parbox[#1]{\apb@width}{#2}}

\newcommand{\Cen}[2]{%
  \ifmeasuring@
    #2%
  \else
    \makebox[\ifcase\expandafter #1\maxcolumn@widths\fi]{$\displaystyle#2$}%
  \fi
}
\makeatother

\newcommand{\beq}{\begin{equation}\begin{aligned}}
\newcommand{\eeq}{\end{aligned}\end{equation}}

\numberwithin{equation}{section}

\def\beq{\begin{equation}}
\def\eeq{\end{equation}}

\def\Beq{\begin{equation}\begin{aligned}}
\def\Eeq{\end{aligned}\end{equation}}

\def\bea{\begin{eqnarray}}
\def\eea{\end{eqnarray}}

\def\beq{\begin{equation}}
\def\eeq{\end{equation}}
\def\bea{\begin{eqnarray}}
\def\eea{\end{eqnarray}}

\def\bp{\boldsymbol{p}}
\def\bP{\boldsymbol{P}}
\def\bk{\boldsymbol{k}}
\def\bK{\boldsymbol{K}}
\def\bx{\boldsymbol{x}}

\DeclareRobustCommand{\SkipTocEntry}[4]{}
\DeclareSymbolFont{extraup}{U}{zavm}{m}{n}
\DeclareMathSymbol{\varheart}{\mathalpha}{extraup}{86}
\DeclareMathSymbol{\vardiamond}{\mathalpha}{extraup}{87}

\newcommand{\ep}{\epsilon}

\begin{document}


\title{Radiative (P)reheating and Non-thermal Leptogenesis}
\author{I. Ernesto Ch\'avez M.}
\email{inti@estudiantes.fisica.unam.mx}
\author{Marcos A.~G.~Garcia}
\email{marcos.garcia@fisica.unam.mx}
\author{Manfred Kraus}
\email{mkraus@fisica.unam.mx}
\author{J. Carlos N\'u\~nez-\'Avila}
\email{josecarlosn@estudiantes.fisica.unam.mx}
\vspace{0.5cm}

 \affiliation{
Departamento de F\'isica Te\'orica, Instituto de F\'isica, Universidad Nacional Aut\'onoma de M\'exico, Ciudad de M\'exico C.P. 04510, Mexico}

\date{\today}

\begin{abstract} 
We study reheating and leptogenesis in a minimal scenario in which an inflaton with a
quartic attractor potential couples to the visible sector only through a Yukawa interaction
with right-handed neutrinos (RHNs). The direct decay of the inflaton into RHNs can lead to successful non-thermal leptogenesis, largely independent of the details of reheating. We find however that the observed asymmetry is recovered in the non-perturbative regime for RHN production, where Pauli blocking can suppress it by up to three orders of magnitude relative to the Boltzmann estimate. The same inflaton coupling, together with the neutrino Yukawa interaction responsible for light-neutrino masses, further induces at one loop the decay of the inflaton into Higgs bosons. We show that this bosonic channel reheats the universe well above the electroweak scale, with
$T_{\rm reh}\sim 10^{7}$--$10^{9}\,{\rm GeV}$ for RHN masses $M_N=10^{12}\,{\rm GeV}$, even after
the inflaton has fragmented, as we verify by combining lattice simulations with a perturbative
description of the decays. Finally, we show that the loop-induced, inflaton-dependent Higgs
mass can drive a parametric resonance of the Higgs field (a radiative preheating stage) which, together with Bose-enhanced inflaton particle decays, dominates the energy transfer out of the inflaton for leptogenesis-compatible couplings.
\end{abstract}

\maketitle
%
%
%

\section{Introduction}

The (re)population of the universe after the primordial inflationary epoch represents simultaneously one of the most important milestones in the cosmological evolution, and one of the least understood. This {\em reheating} of the universe after inflation is the origin of all matter and energy, visible or dark. For the visible sector reheating provides the initial conditions for the emergence of the hot primordial plasma responsible for the origin of the first chemical elements (Big Bang Nucleosynthesis, BBN) and the Cosmic Microwave Background (CMB). The population of the dark sector can proceed in turn via the annihilation of Standard Model particles through the freeze-out or freeze-in mechanisms~\cite{Srednicki:1988ce,Gondolo:1990dk,Hall:2009bx}, from the decay of the inflaton~\cite{Allahverdi:2002nb,Chung:1998rq,Kaneta:2019zgw,Garcia:2020eof}, or be seeded gravitationally from the rapid background expansion~\cite{Ford:1986sy,Chung:1998zb,Kuzmin:1998uv,Kolb:2023ydq}. The large class of possible interactions between the inflationary and the matter sectors, and the erasure of the dependence on initial conditions that thermal equilibrium entails, makes it difficult, however, to contrast predictions with observations. For a given inflationary model, one of the best handles that we have on the dynamics of reheating corresponds to the dependence of the tilt of the primordial scalar spectrum, $n_s$, on the amount of expansion and dilution of the energy density of the universe during reheating~\cite{Liddle:2003as,Martin:2010kz}. For Starobinsky-like models, with matter-like expansion during reheating, the range of the tilt corresponds to $n_s\simeq 0.954-0.965$ for reheating temperatures $T_{\rm reh}\simeq 2\,{\rm MeV}-10^{15}{\rm GeV}$~\cite{Ellis:2021kad}.

The aforementioned uncertainty motivates the study of scenarios that require minimal extensions of the Standard Model (SM), and which provide definite predictions for cosmological observables. For example, a potential for the inflaton field $\phi$ with a quartic minimum, such as the quartic Starobinsky model (or quartic E-model)~\cite{Ellis:2013nxa,Kallosh:2015zsa,Carrasco:2015rva,Ellis:2019bmm}:
\beq\label{eq:Vphi}
V(\phi) \;=\; \frac{3}{4}\lambda M_P^4\left( 1- e^{-\sqrt{\frac{2}{3}}\frac{\phi}{M_P} } \right)^4\,,
\eeq
(with $M_P\simeq 2.435\times 10^{18}\,{\rm GeV}$ the reduced Planck mass) provides a sharp transition from accelerated expansion with equation-of-state parameter $w\simeq -1$ for $\phi>\phi_{\rm end}\simeq 1.16 M_P$, to a radiation-like era with $w\simeq 1/3$ for $\phi<\phi_{\rm end}$, originated from the anharmonic oscillation of $\phi$.~\footnote{We use the subscript `end' for quantities evaluated at the end of inflation.} This leaves no room for uncertainties in the computation of the number of $e$-folds ($N_*$) of expansion between the horizon exit of the pivot scale $k_*$ and the end of inflation, and therefore, on the determination of the spectral tilt. For the {\em Planck} pivot scale $k_{*}=0.05\,{\rm Mpc}^{-1}$, horizon exit
occurs at $\phi_*\simeq 6.18\,M_P$, $N_*\simeq 55.8$ $e$-folds before the end of inflation,
which gives $n_s\simeq 0.965$~\cite{Ellis:2025zrf}. This value is compatible with the most recent CMB data: it lies within $1\sigma$ of the combined {\em Planck}+ACT+SPT-3G (CMB-SPA) determination, and within $\sim 3\sigma$ of the higher values obtained when CMB lensing and DESI BAO data are included~\cite{AtacamaCosmologyTelescope:2025blo,AtacamaCosmologyTelescope:2025nti,SPT-3G:2025bzu,Ellis:2025zrf}. Reheating can in turn be achieved by introducing couplings to the visible sector. Extending the SM with a right-handed neutrino (RHN) sector, required for neutrino masses via the seesaw mechanism~\cite{Minkowski:1977sc,Yanagida:1979as,Gell-Mann:1979vob,Mohapatra:1979ia}, we can write the following interaction terms if we restrict ourselves to renormalizable operators with dimensionless couplings,
\begin{align}
\mathcal{L}_{\phi H}\;&=\; -\lambda_{\phi H}\phi^2|H|^2\,,\\ \label{eq:yphinuR}
\mathcal{L}_{\phi N} \;&=\; -\frac{1}{2}y_{\phi}\phi\bar{N}N\,.
\end{align}
In this context $H$ and $N$ denote the Higgs and (Majorana) RHN fields, respectively.

In the present work we focus on the second interaction term. As it is well known, such a channel can be responsible for the origin of the matter-antimatter asymmetry by means of leptogenesis~\cite{Fukugita:1986hr,Lazarides:1990huy,Asaka:1999yd,Davidson:2008bu}. The non-thermally produced right-handed states are unstable and decay into light neutrinos, producing a primordial lepton asymmetry that is subsequently processed into a baryon asymmetry via the electroweak sphaleron process~\cite{Klinkhamer:1984di,Kuzmin:1985mm,Arnold:1987mh,Arnold:1987zg,Khlebnikov:1988sr}. Conventionally a large reheating temperature is assumed in order for the $L\rightarrow B$ conversion to occur after the end of reheating, $T_{\rm reh}>T_{\rm sph}\simeq 130\,{\rm GeV}$~\cite{Kuzmin:1985mm,DOnofrio:2014rug}. Nevertheless, as it was recently shown, for the potential (\ref{eq:Vphi}) the observed asymmetry can be obtained even for $T_{\rm reh}<T_{\rm sph}$, assuming reheating proceeds through an independent (fermionic) decay channel~\cite{Garcia:2026ulw}. 

Importantly, reheating cannot be fully completed if one assumes that the only coupling between matter and inflaton is (\ref{eq:yphinuR}) and that the right-handed neutrinos with mass $M_N$ are the final state of the decay process. For heavy $N$ the decay becomes quickly suppressed as the effective mass of the inflaton decreases below $M_N$: $m_{\phi}^2=4\lambda\phi_0^2$, with $\phi_0$ the amplitude of the oscillation, which decreases due to the redshift as $\phi_0\propto a^{-1}$. For light RHNs non-perturbative and quantum-statistical effects severely limit the fermion production rate. Large Yukawa couplings give rise to parametric resonant effects, which for spin-1/2 particles lead to the rapid saturation of occupation numbers, limiting further production~\cite{Baacke:1998di,Greene:1998nh,Giudice:1999fb,Greene:2000ew,Peloso:2000hy,Kanemura:2025rct}. For small Yukawa couplings, the self-interaction of the inflaton field leads to the resonant growth of its fluctuations, eventually {\em fragmenting} it in favor of a collection of light free particles. If this fragmentation occurs prior to the end of reheating, the even more rapidly decreasing inflaton mass, and Pauli-blocking effects, make reheating above the BBN temperature impossible, in the absence of a rapid thermalization of $N$~\cite{Bhusal:2025oqg}.

In the present work we show that the Yukawa interaction (\ref{eq:yphinuR}) can in fact not only be responsible for baryogenesis, but also account for reheating, if we go beyond tree-level interactions and consider the decay of the inflaton into the Higgs field which arises at one loop. This bosonic decay channel is free from quantum-statistical suppression and can reheat the universe even in the presence of inflaton fragmentation. We compute the corresponding decay rate for arbitrary inflaton and right-handed neutrino
masses, and find reheating temperatures well above the electroweak scale for neutrino Yukawa
couplings consistent with the observed light-neutrino mass scale. Moreover, we show that the
inflaton-dependent Higgs mass induced at one loop can drive the resonant growth of the Higgs
field, leading to a radiative preheating stage.

The structure of this paper is as follows. In Section~\ref{sec:fragmentation} we review the
post-inflationary dynamics of the quartic E-model, including the fragmentation of the inflaton
condensate, which we track with lattice simulations. In Section~\ref{sec:RHN} we compute the
production of right-handed neutrinos during reheating, comparing the perturbative estimate with
the non-perturbative solution of the Dirac equation in the oscillating background, and
discussing the role of Pauli blocking and gravitational production. The implications for
non-thermal leptogenesis are discussed in Section~\ref{sec:leptogenesis}. In
Section~\ref{sec:radreh} we present the radiative decay of the inflaton into Higgs bosons and
determine the reheating temperature, both for the coherent condensate and after
fragmentation. Section~\ref{sec:preheating} is devoted to the non-perturbative production of
the Higgs induced by its loop-generated, inflaton-dependent mass. Our conclusions are
summarized in Section~\ref{sec:conclusions}. The details of the loop computation are
collected in Appendices~\ref{app:decay} and~\ref{app:selfenergy}.

\section{Inflaton fragmentation}\label{sec:fragmentation}

As motivated in the introduction, we will consider for the inflationary sector the quartic Starobinsky model with potential (\ref{eq:Vphi}). The magnitude of the coupling $\lambda$ is determined by the amplitude of the scalar power spectrum. At the {\em Planck} pivot scale, the measured amplitude of $A_s = 2.1\times 10^{-9}$ requires $\lambda\simeq 1.5\times 10^{-10}$~\cite{Planck:2018vyg,Planck:2018jri,Garcia:2020wiy,Ellis:2025zrf}. The coherent oscillation regime starts after the end of inflation, corresponding to $\ddot{a}=0$ or $\phi=\phi_{\rm end}$. In the limit when the interaction of $\phi$ with other fields can be disregarded, the background evolution can be described by the coupled system of equations,
\begin{align}\label{eq:infreh1}
\ddot{\phi} + 3H\dot{\phi} +\partial_{\phi}V(\phi) \;&=\;0\,,\\ \label{eq:infreh2}
\frac{1}{2}\dot{\phi}^2 + V(\phi) \;&=\; 3H^2 M_P^2\,.
\end{align}
Here dots denote derivatives with respect to the cosmic time of a flat Friedmann-Lema\^{i}tre-Robertson-Walker (FLRW) background with scale factor $a$ and Hubble parameter $H=\dot{a}/a$. During reheating, we can approximate
\beq
V(\phi) \;\simeq\; \frac{1}{3}\lambda\phi^4\,,\quad (\phi\ll M_P)\,.
\eeq

An approximate solution to the system (\ref{eq:infreh1})-(\ref{eq:infreh2}) can be constructed by separating the motion of $\phi$ into the product of a decreasing envelope function $\phi_0$, encoding the effect of expansion, and an oscillatory function $\mathcal{P}$. In conformal time, $d\tau=dt/a$, this corresponds to
\begin{align}
\phi(\tau) \;&\simeq\; \phi_0(\tau)\cdot \mathcal{P}(\tau)\\
&=\;\phi_{\rm end}\left(\frac{a_{\rm end}}{a(\tau)}\right)\cdot {\rm sn}\left( \frac{m_{\rm end}}{\sqrt{6}}(\tau-\tau_{\rm end}),-1\right)\,,\nonumber
\end{align}
where ${\rm sn}$ denotes the Jacobi elliptic function. The parameter $m_{\rm end}$ is defined as the effective mass of the inflaton at the beginning of reheating,
\begin{align}\notag
m_{\phi}^2(\tau) \;&\equiv\; \partial_{\phi}^2V(\phi_0(\tau)) \;\simeq\; 4\lambda\phi_0^2(\tau)\\
&\simeq\; 4\lambda \phi_{\rm end}^2\left(\frac{a_{\rm end}}{a(\tau)}\right)^2 \;\equiv\; m_{\rm end}^2\left(\frac{a_{\rm end}}{a(\tau)}\right)^2\,.
\end{align}
(see \cite{Garcia:2020wiy,Garcia:2023eol} for further details).

The spatial homogeneity of the inflaton is not maintained indefinitely, since the self-interaction drives the growth of the inflaton fluctuations $\delta\phi(\bx,t)$. At linear order, they satisfy the equation
\beq\label{eq:deltaphieq}
\ddot{\delta\phi} + 3H\dot{\delta\phi} - \frac{\nabla^2\delta\phi}{a^2} + 4\lambda\phi(t)^2\delta\phi \;=\;0\,.
\eeq
Equivalently, switching to conformal time ($'=d/d\tau$) and introducing the canonically normalized field $X=a\,\delta\phi$, the dynamics can be tracked by solving the equations
\beq\label{eq:Xkeqs}
X_k'' + \omega_k^2 X_k \;=\;0\,,
\eeq
with
\beq\label{eq:omegak}
\omega_k^2 \;=\; k^2 - \frac{a''}{a} + 4\lambda\phi^2a^2\,,
\eeq
for the mode-functions $X_k$, defined via the canonical quantization of the $X$ field:
\beq\label{eq:Xk}
X(\bx,\tau) = \int \frac{d^3\bk}{(2\pi)^{3/2}}\,e^{-i\bk\cdot\bx}\left[ X_{k}(\tau) a_{\bk} + X_k^{*}(\tau)a_{-\bk}^{\dagger}\right]\,.
\eeq
The annihilation ($a_{\bk}$) and creation ($a_{\bk}^{\dagger}$) operators satisfy the canonical commutation relations $[a_{\bk},a_{\bk'}]=[a_{\bk}^{\dagger},a_{\bk'}^{\dagger}]=0$, $[a_{\bk},a_{\bk'}^{\dagger}]=\delta(\bk-\bk')$. The mode functions $X_k$ are subject to the Wronskian constraint $X_k X_k^{*\prime}-X_k'X_k^* = i$, and initialized in the Bunch-Davies vacuum deep inside the horizon.

After the first few oscillations, the second term for $\omega_k$ in (\ref{eq:omegak}) can be neglected, and the equations (\ref{eq:Xkeqs}) take a particular form of Hill's equation, which can develop parametric resonance~\cite{Magnus2004-br,Greene:1997fu}. In particular, mode-functions within the resonance band with $0.71\lesssim k/m_{\rm end}\lesssim 0.76$ will experience a rapid exponential growth, driving the system into the non-linear regime after a few $e$-folds. This approximately coincides with the moment at which the energy density associated with the fluctuations~\cite{Khlebnikov:1996mc,Kofman:1997yn,Garcia:2021iag}
\beq\label{eq:rhodeltaphi}
\rho_{\delta\phi} \;=\; \frac{1}{2(2\pi)^3a^4}\int d^3\bk\,\left|\omega_{k}X_k-iX_k'\right|^2\,,
\eeq
becomes comparable to the background energy density. When this occurs, couplings between different momentum modes cannot be ignored, which leads to the redistribution of energy outside the narrow resonance band. Large spatial gradients are generated and the inflaton condensate is said to be {\em fragmented}, fully losing its spatial homogeneity. The subsequent dynamics must be tracked by means of the solution of the full equation
\beq
\ddot{\phi}+3H\dot{\phi} - \frac{\nabla^2\phi}{a^2} + \partial_{\phi}V \;=\; 0\,,
\eeq
which can be done with the help of publicly available lattice codes such as \texttt{$\mathcal{C}\text{osmo}\mathcal{L}\text{attice}$}~\cite{Figueroa:2020rrl,Figueroa:2021yhd}.

\begin{figure}[!t]
\centering
    \includegraphics[width=\columnwidth]{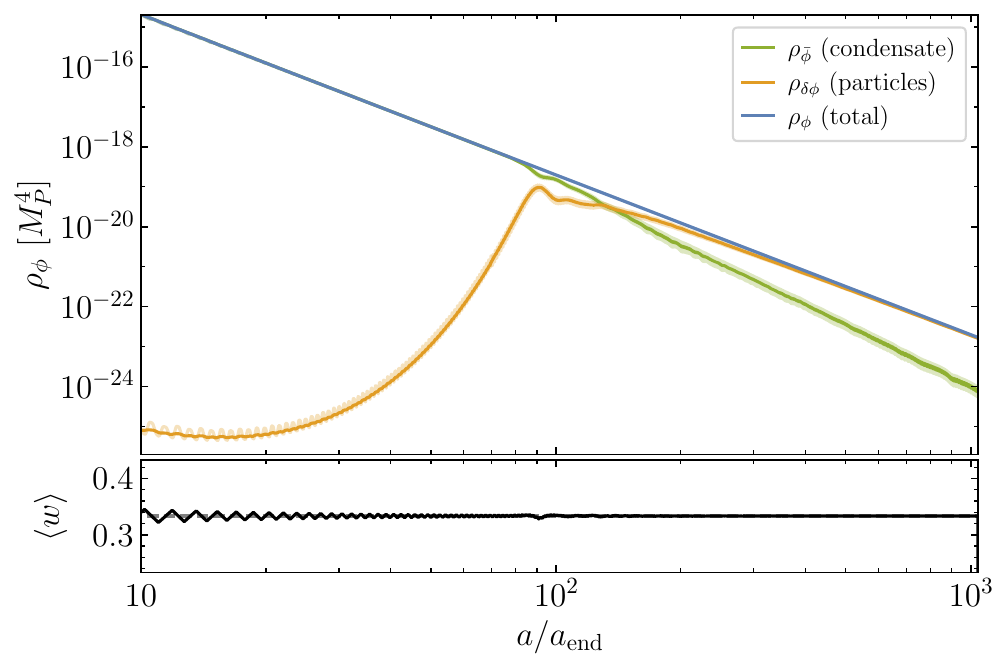}
    \caption{Top: Time evolution in the early stages of reheating of the total inflaton energy density (blue), the energy density of the homogeneous (condensate) component (green), and the energy density of the inhomogeneous fluctuations (orange). For $a/a_{\rm end}<70$ the solution is obtained from the linear approximation (\ref{eq:rhodeltaphi}). At later times the lattice results are shown. Bottom: Oscillation-averaged equation of state.}
    \label{fig:frag}
\end{figure}

\begin{figure}[!t]
\centering
    \includegraphics[width=\columnwidth]{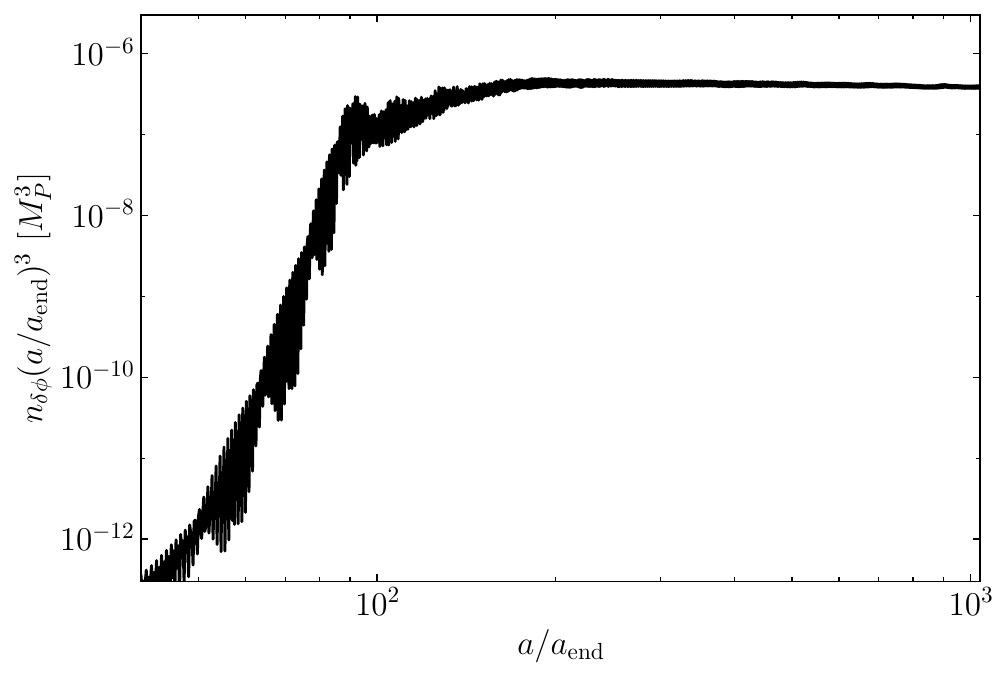}
    \caption{Comoving number density of inflaton particles during the fragmentation process.}
    \label{fig:ndeltaphi}
\end{figure}

The evolution of the energy density of the inflaton during the early stages of reheating is shown in Fig.~\ref{fig:frag}. The blue curve corresponds to the total energy density of the inflaton, including both the condensate and fluctuations contributions. In the lattice it is determined as the spatial average of the kinetic, gradient and potential contributions,
\beq
\rho_{\phi} \;=\; \overline{\frac{1}{2}\dot{\phi}^2 + \frac{1}{2a^2}(\nabla\phi)^2+V(\phi)}\,.
\eeq
Throughout reheating this energy density redshifts as radiation~\cite{Lozanov:2016hid,Lozanov:2017hjm}. The green curve in turn depicts the energy density of the condensate component of the field, approximated as~\cite{Garcia:2021iag},
\beq
\rho_{\bar{\phi}}\;=\; \frac{1}{2}\bar{\dot{\phi}}^2 + V(\bar{\phi})\,.
\eeq
Finally, the orange curve corresponds to the energy density of the inflaton fluctuations (particles). In the linear regime, for $a/a_{\rm end}\lesssim 70$ it is computed from Eq.~(\ref{eq:rhodeltaphi}). In the non-linear regime, with $a/a_{\rm end}\gtrsim 70$, it is approximated as the difference $\rho_{\delta\phi}=\rho_{\phi}-\rho_{\bar{\phi}}$. 
It is clear that, due to the resonant growth of fluctuations, fragmentation occurs around $a_{\rm frag}\simeq 130 a_{\rm end}$. After this point the condensate becomes a subdominant contributor to the energy density, and the evolution is dominated by $\delta\phi$. Fig.~\ref{fig:ndeltaphi} shows in turn the evolution of the comoving number density of the inflaton fluctuations 
\beq
n_{\delta\phi}\left(\frac{a}{a_{\rm end}}\right)^3 \;=\; \frac{1}{(2\pi)^3}\int \frac{d^3\bk}{2\omega_k}\,\left|\omega_{k}X_k-iX_k'\right|^2\,,
\eeq
as a function of the scale factor during the fragmentation process. Clearly, the number of inflaton particles grows exponentially via parametric resonance until backreaction is reached. When the condensate becomes subdominant the comoving number of inflatons is conserved, except for subsequent particle decays. For further details see~\cite{Garcia:2023eol,Garcia:2023dyf}.

\section{Right-handed neutrino production}\label{sec:RHN}

We now turn to explore the tree-level consequences of the presence of the coupling (\ref{eq:yphinuR}), namely the production of right-handed neutrinos from inflaton decay. To keep the analysis simple, and to allow for a straightforward comparison with the earlier results of~\cite{Garcia:2026ulw}, we assume that out of the expected three massive RHNs, only the lightest can be produced during reheating. Namely, $M_{2,3}\gg m_{\rm end} > 2M_1\equiv 2M_N$, with our numerical benchmark mass being $M_N=10^{12}\,{\rm GeV}$. For this value the inflaton becomes lighter than all RHNs prior to fragmentation, which allows us to treat the production process in the coherent-$\phi$ approximation, using perturbative and non-perturbative techniques.

In the Boltzmann approximation, assuming Pauli blocking effects for the production of $N$ can be disregarded, the number density of right-handed neutrinos produced from the decay of the inflaton can be estimated by~\cite{Nurmi:2015ema,Garcia:2020wiy}
\begin{align}\notag
&\dot{n}_N + 3Hn_N \;=\\ \label{eq:boltzn}
&\sum_{n=1}^{\infty} \int \frac{d^3\bp}{(2\pi)^3 2p^0}\frac{d^3\bp'}{(2\pi)^3 2p^{0\prime}}(2\pi)^4\delta^{(4)}(k_n-p-p') |\mathcal{M}_n|^2\,,
\end{align}
where $k_n=(E_n,\boldsymbol{0})$ denote the momenta of the $n$-th harmonic oscillation mode of the inflaton, and $\mathcal{M}_n$ their transition amplitudes from the coherent state $|\phi\rangle$ to the final state with two $N$. Denoting by
\beq
\omega \;=\; m_{\phi} \sqrt{\frac{2\pi}{3}}\frac{\Gamma(\frac{3}{4})}{\Gamma(\frac{1}{4})} \;\simeq\; 0.49\,m_{\phi}\,,
\eeq
the frequency of the oscillation of $\phi$, we can write $E_n=n\omega$. The amplitudes $\mathcal{M}_n$ can be computed by simply replacing $\phi=\phi_0\mathcal{P}_n$ and absorbing it into the interaction coefficient,
\beq
\mathcal{M}_n \;=\; y_{\phi}\phi_0\mathcal{P}_n\bar{u}(p)v(p')\,.
\eeq
Integration of the phase space integral and substitution of $\phi_0$ in favor of $\rho_{\phi},m_{\phi}$ gives the following form for the Boltzmann equation,
\beq\label{eq:Boltzmanint}
\dot{n}_N + 3Hn_N \;=\; \left(\frac{\alpha_n^2 y_{\phi}^2 }{4\pi}m_{\phi}\right)\left(\frac{\rho_{\phi}}{m_{\phi}}\right)\,,
    \eeq
where we have not canceled the inflaton mass to make evident the form of an effective decay rate times the $\phi$ number density of the collision term. The time-dependent coefficient $\alpha_n^2$ is given by
\beq\label{eq:alphan}
\alpha_n^2 \;=\; 12\left(\frac{\omega}{m_{\phi}}\right)^2 \sum_{n=1}^{\infty} n^2|\mathcal{P}_n|^2 \left(1- \left(\frac{2 M_N}{n\omega}\right)^2\right)^{3/2}_{+}\,,
\eeq
where $(1-x)_+ \equiv (1-x)\theta(1-x)$. For $m_{\phi}\gg M_N$, $\alpha_n^2=2/3$.

As discussed earlier, the $N$ direct production channel is open when reheating starts, since $m_{\rm end}\simeq 5\times 10^{13}\,{\rm GeV}>2M_N$. Thus, during this early stage of reheating the coefficient $\alpha_n$ can be treated as a constant, and switching to the scale factor variable the Boltzmann equation (\ref{eq:Boltzmanint}) simplifies to
\beq\label{eq:Boltzmannsimp}
\frac{d}{da}(n_N a^3) \;\simeq\; \frac{y_{\phi}^2\alpha_n^2}{4\pi}\sqrt{3\rho_{\rm end}}M_P\,,\quad (m_{\phi}\gg M_N)
\eeq
with $\rho_{\rm end}\simeq (5.2\times 10^{15}\,{\rm GeV})^4$ the energy density at the end of inflation. The final comoving number density can then be approximated by integrating up to the kinematic cutoff, which we estimate as the vanishing of the first term in the sum (\ref{eq:alphan}). That is, when $\omega=2M_N$, or equivalently, when $a=a_N$, with
\beq
a_N^2 \;=\; \frac{\sqrt{3\lambda\rho_{\rm end}}}{M_N^2}\left(\frac{\omega}{m_{\phi}}\right)^2a_{\rm end}^2\,.
\eeq
Denoting by $n_{N,{\rm co}}=n_N\left(a/a_{\rm end}\right)^3$ the final comoving number density of RHNs, solution of (\ref{eq:Boltzmannsimp}) therefore gives
\beq\label{eq:nRpert}
n_{N,{\rm co}} \;\simeq\; \frac{y_{\phi}^2\alpha_n^2\lambda^{1/4}}{4\pi}\left( 3\rho_{\rm end}\right)^{3/4}\left(\frac{M_P}{M_N}\right)\left(\frac{\omega}{m_{\phi}}\right)\,.
\eeq

\begin{figure}[!t]
\centering
    \includegraphics[width=\columnwidth]{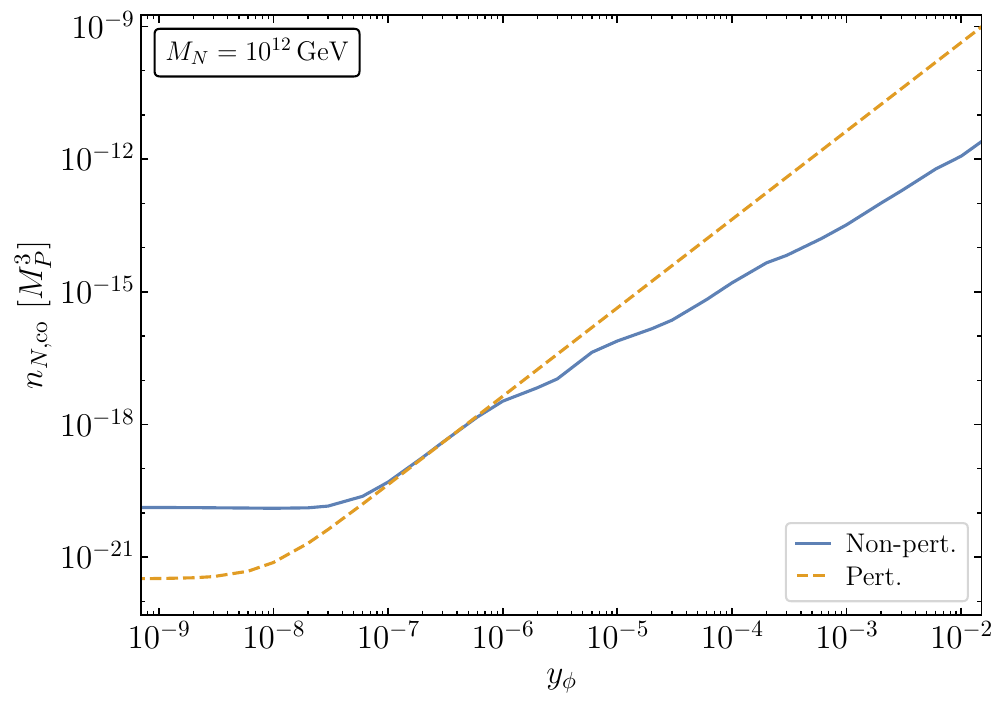}
    \caption{Right-handed neutrino final comoving number density as function of the Yukawa coupling $y_{\phi}$. Dashed: the solution of the Boltzmann equation (\ref{eq:npertfull}). Solid: the non-perturbative integral (\ref{eq:nNnp}).}
    \label{fig:nR}
\end{figure}

The exact result of numerically integrating Eq.~(\ref{eq:Boltzmanint}) for $n_{N,{\rm co}}$ is shown in Fig.~\ref{fig:nR} as a function of $y_{\phi}$ (dashed orange line). Relative to it the analytical approximation overestimates the final number density by a factor of 1.4 across the range of couplings considered. For $y_{\phi}\gtrsim 10^{-8}$ the line follows the quadratic dependence on the Yukawa coupling $y_{\phi}$. However, for smaller values the perturbative result saturates to a minimum value, which corresponds to graviton-mediated RHN production; that is, gravitational production through inflaton scattering. The perturbative estimate for this process corresponds to a squared amplitude in (\ref{eq:boltzn}) of~\cite{Clery:2021bwz}
\beq
|\mathcal{M}_n^{\rm grav}|^2 = \frac{2\rho_\phi^2}{M_P^4}\frac{M_N^2}{n^2\omega^2}
\left(1-\frac{4M_N^2}{n^2\omega^2}\right)\left|(\mathcal{P}^4)_n\right|^2 .
\eeq
The Boltzmann equation (\ref{eq:Boltzmanint}) is then replaced by 
\beq\label{eq:npertfull}
\dot{n}_N+3Hn_N \;=\; R^{y_{\phi}}+R^{\rm grav}\,,
\eeq
where $R^{y_{\phi}}$ is the right-hand side of (\ref{eq:Boltzmanint}), and 
\beq
R^{\rm grav} \;=\; \frac{\rho_\phi^2}{4\pi M_P^4} \left( \frac{M_N}{m_{\phi}} \right)^2 \beta_n^2\,,
\eeq
with
\begin{equation}
    \beta_n^2 = \left(\frac{m_{\phi}}{\omega}\right)^2\sum_{n=1}^{\infty} \frac{1}{n^2} \left|(\mathcal{P}^4)_n \right|^2  \left( 1 - \left(\frac{2 M_N}{n\omega}\right)^2 \right)^{3/2}.
\end{equation}
For $m_{\phi}\gg M_N$, $\beta_{n}^2\simeq 0.061$. We note that in this case only the even (in $n$) harmonics contribute to the amplitude expansion. Therefore, to estimate the final number density from gravitational production, we consider a kinematic cutoff at $a=2a_N$. Integrating this equation during the early stages of reheating, the comoving number density is estimated as
\begin{equation}\label{eq:nRgrav}
    n_{N,{\rm co}} \simeq \frac{\sqrt{3} \rho_{\text{end}}^{3/2} }{4\pi M_P^3}  \left( \frac{M_N}{m_{\rm end}} \right)^2 \beta_n^2 \left( 1 - \frac{a_{\rm end}}{2a_N}\right).
\end{equation}
This estimate corresponds to the dominant, horizontal, contribution to the perturbative estimate for $n_{N,{\rm co}}$ in Fig.~\ref{fig:nR} at $y_{\phi}\lesssim 10^{-8}$.\par\medskip

As we now demonstrate, the previous perturbative estimate for the RHN number density is however inadequate for a wide range of Yukawa couplings. On the one hand, in the very weak coupling regime, with $y_{\phi}\rightarrow 0$, the approximation (\ref{eq:nRgrav}) neglects the production of particles induced by the rapidly expanding background during inflation and the transition to the coherent oscillation regime~\cite{Chung:2011ck,Ema:2019yrd,Herring:2020cah,Kaneta:2022gug,Hashiba:2022bzi,Kolb:2023ydq}. On the other hand, for couplings $y_{\phi}\gtrsim 10^{-6}$ the rapid oscillation of the inflaton field leads to the parametric excitation of the RHN mode-functions that requires a non-perturbative estimate of the right-handed neutrino occupation numbers~\cite{Kanemura:2025rct,Zhao:2026gps}.

Both shortcomings of the Boltzmann approximation can be overcome by solving directly the spin-1/2 field dynamics in the Heisenberg picture; that is, the direct solution of the Dirac equation in the expanding background during inflation and reheating. Prior to fragmentation, the inflaton can be approximated as a spatially homogeneous, classical field, so that the equation of motion for the right-handed field is given by
\beq\label{eq:Diraceq}
(i\bar{\gamma}^{\mu}\nabla_{\mu} - M_{N} - y_{\phi}\phi)N \;=\; 0\,.
\eeq
Here the curved-space gamma matrices are defined in terms of their flat spacetime versions as $\bar{\gamma}^{\mu}=e^{\mu}_a\gamma^a$, with $e^{\mu}_a$ the components of the metric tetrad. The covariant derivative is defined in terms of the spin connection components $\omega_{\mu ab}$ and the Lorentz algebra generators $S^{ab}=\frac{i}{4}[\gamma^a,\gamma^b]$ as
\beq
\nabla_{\mu} \;=\; \partial_{\mu} - \frac{i}{2}\omega_{\mu a b}S^{ab}\,.
\eeq

In a flat FLRW background the equation of motion can be simplified upon the introduction of conformal time $\tau$ and the canonically normalized Majorana field $\Psi=a^{3/2}N$~\cite{Greene:1998nh,Peloso:2000hy}. Its spectral expansion is written as
\begin{align}\notag
\Psi(\tau,\bx) \;=\; \sum_{s=\pm}\int &\frac{d^3\bp}{(2\pi)^{3/2}}\,e^{-i\bp\cdot\bx}\\
&\times \left(u_p^{(s)}(\tau) b_{\bp}^{(s)} + v_p^{(s)}(\tau) b_{-\bp}^{(s)\dagger}\right)\,,
\end{align}
where the ladder operators satisfy the usual anticommutation relations, $\{b_{\bp}^{(s)},b_{\bp'}^{(s)\dagger}\} =\delta_{ss'}\delta^{(3)}(\bp-\bp')$, with all other anticommutators vanishing. The spinor mode functions satisfy the relation $v_p^{(s)}=\mathcal{C}\bar{u}_p^{(s)\,T}$, with $\mathcal{C}=i\gamma^2\gamma^0$ the charge conjugation matrix. In the Dirac representation for the $\gamma$-matrices one can further write
\beq
u_p^{(s)}(\tau) \;=\; \left( \begin{matrix}
U_1^{(s)}(\tau) \xi^s(\bp)\\
U_2^{(s)}(\tau)(\boldsymbol{\sigma}\cdot\hat{\bp})\xi^s(\bp)
\end{matrix} \right)\,,
\eeq
where $\boldsymbol{\sigma}$ denotes the Pauli matrix vector, and $\xi^s$ the eigenspinors of the helicity operator, $(\boldsymbol{\sigma}\cdot\hat{\bp})\xi^s=s\xi^s$. Substitution into Eq.~(\ref{eq:Diraceq}) yields the dynamical equations
\beq
\label{eq:diraceq1}
\begin{aligned}
U_1^{(s)\,\prime}(\tau) \;& =\; -i p U_2^{(s)}(\tau) - i a (M_N + y_{\phi}\phi) U_1^{(s)}(\tau)\,,\\
U_2^{(s)\, \prime}(\tau) \;& =\; -i p U_1^{(s)}(\tau) + i a (M_N + y_{\phi}\phi) U_2^{(s)}(\tau)\,.
\end{aligned}
\eeq
The solutions are subject to the constraint $|U_1^{(s)}|^2+|U_2^{(s)}|^2=1$ imposed by the anticommutation relations of $\Psi$. Initial conditions correspond to the Bunch-Davies mode functions deep inside the horizon during inflation~\cite{Adshead:2018oaa},
\begin{align}
U_1^{(s)}(\tau_0) \;&=\; \frac{1}{\sqrt{2}}\sqrt{1+\frac{a(M_N+y_{\phi}\phi)}{\omega_p}}\,,\\ U_2^{(s)}(\tau_0) \;&=\; \frac{1}{\sqrt{2}}\sqrt{1-\frac{a(M_N+y_{\phi}\phi)}{\omega_p}}\,,
\end{align}
where
\beq
\omega_p\;\equiv\; \sqrt{p^2+a^2(M_N+y_{\phi} \phi)^2}\,.
\eeq

In terms of the mode-functions the occupation numbers can be determined~\cite{Greene:2000ew,Nilles:2001fg,Adshead:2018oaa},
\begin{align}\notag
n_p^{(s)} \;=\; \frac{1}{2}\Bigg| &\sqrt{1-\frac{a(M_N+y_{\phi}\phi)}{\omega_p}} U_1^{(s)}\\ \label{eq:np1}
& - \sqrt{1+\frac{a(M_N+y_{\phi}\phi)}{\omega_p}} U_2^{(s)} \Bigg|^2\,.
\end{align}
The comoving number density can then be written as
\beq\label{eq:nNnp}
n_{N,{\rm co}} \;=\; \int \frac{\diff^3\bp}{(2\pi)^3}\, f_{N}(p)\,,
\eeq
where the phase space distribution (PSD) corresponds to
\beq
f_N(p) \;=\; \sum_{s=\pm} n_p^{(s)}\,.
\eeq

\begin{figure}[!t]
\centering
    \includegraphics[width=\columnwidth]{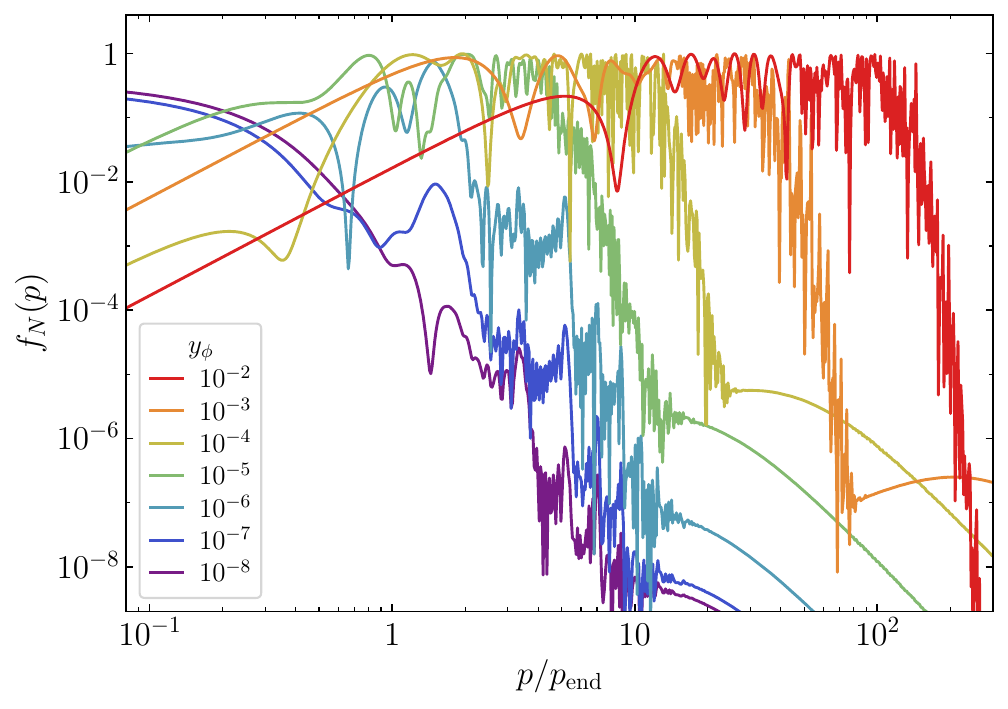}
    \caption{Right-handed neutrino final phase space distribution as function of the Yukawa coupling $y_{\phi}$. Here $M_N=10^{12}\,{\rm GeV}$ and $p_{\rm end}=a_{\rm end}H_{\rm end}$.}
    \label{fig:psd}
\end{figure}

Fig.~\ref{fig:psd} shows the exact numerical results for the PSD of the RHNs for different choices of the Yukawa coupling $y_{\phi}$. In order to allow for the population of modes beyond the perturbative kinematic cutoff (allowed due to collective effects) we evaluate the PSDs at the onset of fragmentation, $a_{\rm frag}/a_{\rm end}\simeq 130$. Beyond this point inflaton particle decays would take over, which are kinematically forbidden. We note that for $y_{\phi}\gtrsim 10^{-6}$ Pauli exclusion plays an important role in suppressing the production of RHNs at low comoving momentum, requiring the population of UV modes. The end result is a reduction of the final comoving number density relative to the perturbative approximation (\ref{eq:nRpert}), as the continuous blue curve in Fig.~\ref{fig:nR} shows. We note that for large couplings, $y_{\phi}\gtrsim 10^{-2}$, the suppression is of over three orders of magnitude. 

On the opposite side of the parameter space, for $y_{\phi}\lesssim 10^{-7}$, we observe the previously mentioned increase in $n_{N,{\rm co}}$ relative to the perturbative approximation, in the gravitational production regime. The perturbative rate $R^{\rm grav}$ only accounts for
the production sourced by the oscillating component of the inflaton stress-energy tensor,
i.e.~for the scattering $\phi\phi\rightarrow h_{\mu\nu}\rightarrow NN$. Due to the conformal invariance of a massless fermion, this rate is suppressed by $(M_N/m_{\phi})^2$, with
$M_N/m_{\rm end}\simeq 0.02$ for our benchmark parameters. However, the mass term also breaks conformal invariance with respect to the background expansion, leading to the non-adiabatic
production of $N$ when $H\sim M_N$~\cite{Chung:2011ck,Ema:2019yrd,Herring:2020cah}. This occurs shortly after the end of
inflation, at $a/a_{\rm end} \simeq (H_{\rm end}/M_N)^{1/2}\simeq 2.5$. The resulting comoving number density is $n_{N,{\rm co}}\sim C\,(M_NH_{\rm end})^{3/2}$, with $C\simeq 0.012$, a factor
$\sim 40$ larger than the perturbative estimate.

\section{Leptogenesis}\label{sec:leptogenesis}

The production of RHNs from inflaton decay naturally provides a mechanism to generate a primordial lepton asymmetry, which would then be processed into a baryon asymmetry via electroweak sphaleron transitions. If we write in shorthand notation the coupling of $N$ with the light neutrinos $\nu$ and the Higgs as
\beq\label{eq:HLN}
\mathcal{L}_{\nu} \;=\; -y_{N}HLN\,,
\eeq
and assume a thermalized, radiation-dominated universe at $T_{\rm sph}\simeq 130\,{\rm GeV}$, then the RHNs will decay into light fields at $T\gtrsim T_{\rm sph}$ if
\beq\label{eq:ylow}
y_N \;\gtrsim\; 8\times 10^{-13}\left(\frac{10^{12}\,{\rm GeV}}{M_N}\right)^{1/2}\,,
\eeq
producing a lepton asymmetry proportional to $\epsilon n_N$, with $\epsilon$ the amount of $CP$-violation in the RHN decays. These decays will also occur after the fragmentation of the inflaton (and therefore will not affect the previous estimates for $n_{N,{\rm co}}$) if
\beq\label{eq:yup}
y_{N}\;\lesssim\; 0.1\left(\frac{10^{12}\,{\rm GeV}}{M_N}\right)^{1/2}\,.
\eeq

In the absence of other sources of RHN production and $B-L$ asymmetry, estimating the final baryon asymmetry is a straightforward exercise. Assuming a SM particle content and no further entropy production after the end of reheating, we have~\cite{Harvey:1990qw}
\beq
Y_B \;=\; \frac{n_B}{s}\bigg|_{T=T_{\rm sph}} \;\simeq\; \frac{28}{79} \frac{\epsilon \, n_N(a_{\rm reh})}{s(a_{\rm reh})}\,.
\eeq
Having in mind the non-perturbative estimate for the RHN number density, we can write
\begin{align}\notag
n_N(a_{\rm reh}) \;&=\; n_N(a_{\rm frag})\left(\frac{a_{\rm frag}}{a_{\rm end}}\right)^3\left(\frac{a_{\rm end}}{a_{\rm reh}}\right)^3\\
&\simeq\; n_{N,{\rm co}} \left(\frac{\pi^2 g_{\rm reh}}{30 \rho_{\rm end}}\right)^{3/4} T_{\rm reh}^3\,,
\end{align}
where $g_{\rm reh}$ denotes the effective number of relativistic degrees of freedom at the end of reheating, and $T_{\rm reh}$ is the reheating temperature,
\beq
\rho_{\rm reh} \;=\; \rho_{\rm end}\left(\frac{a_{\rm end}}{a_{\rm reh}}\right)^{4} \;=\; \frac{\pi^2}{30}g_{\rm reh}T_{\rm reh}^4\,.
\eeq
Analogously,
\beq
s(a_{\rm reh}) \;=\; \frac{2\pi^2}{45}g_{\rm reh}T_{\rm reh}^3\,,
\eeq
where we assume that $T_{\rm reh}\gg T_{\rm BBN}\simeq 4\,{\rm MeV}$. We note then that, provided that (\ref{eq:ylow}) and (\ref{eq:yup}) are satisfied, the final asymmetry is insensitive to the details of the reheating process, and
\begin{align}\notag
Y_B \;&\simeq\; 0.35 \frac{\epsilon\, n_{N,{\rm co}}}{g_{\rm reh}^{1/4}\rho_{\rm end}^{3/4}}\\ \notag
&\simeq 8.7\times 10^{-11}\left(\frac{427/4}{g_{\rm reh}}\right)^{1/4}\left(\frac{\epsilon}{10^{-5}}\right)\\ \label{eq:Ylepto}
&\qquad \times\left(\frac{n_{N,{\rm co}}}{7.9\times 10^{-13} M_P^3}\right)\,.
\end{align}
Substitution of the perturbative estimate (\ref{eq:nRpert}) reproduces the results of~\cite{Garcia:2026ulw}. We note however that, for a fixed amount of $CP$-violation, the perturbative estimate would require a Yukawa coupling $y_{\phi}\simeq 5\times 10^{-4}$ to reproduce the observed asymmetry, while the exact non-perturbative computation fixes $y_{\phi}\simeq 7\times 10^{-3}$. Note that for $M_N=10^{12}\,{\rm GeV}$ the reference value $\epsilon=10^{-5}$ lies below the
Davidson-Ibarra bound, $|\epsilon|\lesssim \frac{3}{16\pi}\frac{M_N m_{\rm atm}}{v^2}\simeq 10^{-4}$~\cite{Davidson:2002qv}, with $m_{\rm atm}=\sqrt{|\Delta m^2_{3\ell}|}\simeq 0.05\,{\rm eV}$.

Other sources of lepton asymmetry in this setup include RHN production from the thermal
bath~\cite{Giudice:2003jh,Buchmuller:2004nz,Hahn-Woernle:2008tsk}, and decays of the inflaton
    into light neutrinos and Higgs mediated by off-shell RHNs~\cite{Allahverdi:2002gz,Clery:2026qcf}. For the former, the RHN abundance produced through inverse decays $LH\rightarrow N$ is bounded by its equilibrium value,
\begin{align}
Y_N^{\rm eq}\;&=\;\frac{n_N^{\rm eq}}{s}\;\simeq\;\frac{45\,g_N}{2\pi^2 g_{\rm reh}}\left(\frac{M_N/T}{2\pi}\right)^{3/2}e^{-M_N/T}\,.
\end{align}
Here $g_N=2$ for the Majorana RHNs. Moreover, any $N$ produced at $T>T_{\rm reh}$ is diluted by the subsequent entropy injection
from inflaton decays. As we show in the next section, $T\propto a^{-1/4}$, which implies that
\begin{align}
Y_N^{\rm th}(a_{\rm reh})\;&\lesssim\;\max_{T_{\rm reh}\leq T\leq T_{\rm max}}\,
Y_N^{\rm eq}(T)\left(\frac{T_{\rm reh}}{T}\right)^9\\
&\simeq\;2.5\times 10^{-6}
\left(\frac{10.5\,T_{\rm reh}}{M_N}\right)^9\,,
\end{align}
where the maximum is reached at $T\simeq M_N/10.5$. For $T_{\rm reh}\lesssim M_N/20$ this is more than three orders of magnitude below the non-thermal abundance required to reproduce the
observed asymmetry, $Y_N\simeq 2.5\times 10^{-5}\,(10^{-5}/\epsilon)$. For analogous reasons the washout of the non-thermal asymmetry by inverse decays (ID) can be disregarded: with $\Gamma_{\rm ID}\sim \Gamma_N (M_N/T)^{3/2}e^{-M_N/T}$ and $\Gamma_N=y_N^2M_N/8\pi$ we have $\Gamma_{\rm ID}/H\lesssim 10^{-3}$ at all times for our benchmark parameters.

In the case of off-shell neutrino and Higgs production, once $\omega<2M_N$ (i.e.~$a>a_N$) the RHN can be integrated out. The lepton-number violating decay $\phi\rightarrow LLHH$ occurs then with a rate
\beq
\Gamma_{\phi\rightarrow LLHH}\;\sim\;\frac{y_{\phi}^2y_N^4}{48(4\pi)^5}\frac{m_{\phi}^5}{M_N^4}\,.
\eeq
Relative to the tree-level rate $\Gamma_{\phi\rightarrow NN}\sim y_{\phi}^2m_{\phi}/8\pi$ at the threshold $\omega\simeq 2M_N$, this
channel is suppressed by $\sim 7\times 10^{-11}(y_N/0.04)^4$, normalized to our benchmark
value of $y_N$ (see Section~\ref{sec:radreh}), and is even more suppressed for the value
$y_N=10^{-3}$ used at the leptogenesis point. The rate subsequently decreases as $m_{\phi}^5\propto a^{-5}$, with the corresponding number of leptons produced remaining smaller than $n_{N,{\rm co}}$ by
many orders of magnitude, even accounting for the Pauli-blocking suppression of the latter. We note that with regard to reheating, this off-shell channel is also always subdominant to the radiative decay $\phi\rightarrow HH$ that we discuss in the following section.

\section{Radiative reheating}\label{sec:radreh}

We now discuss the decay of the inflaton and the eventual reheating of the universe under the assumption that it is driven by the Yukawa coupling (\ref{eq:yphinuR}), and assuming that the perturbative (Boltzmann) picture is applicable. That is, we will disregard the effect of short time-scale oscillations in the dynamics and potential backreaction effects on the inflaton other than the dissipation of its energy density. We will also ignore the quantum statistics of the daughter particles. We will nevertheless come back to discuss the validity of these approximations in Section~\ref{sec:preheating}.

\begin{figure}[!t]
\centering
    \includegraphics[width=0.5\columnwidth]{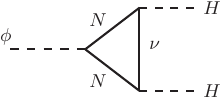}
    \caption{Two-body decays of the inflaton to Higgses.}
    \label{fig:loop1}
\end{figure}

\begin{figure*}[!t]
\centering
    \includegraphics[width=0.49\textwidth]{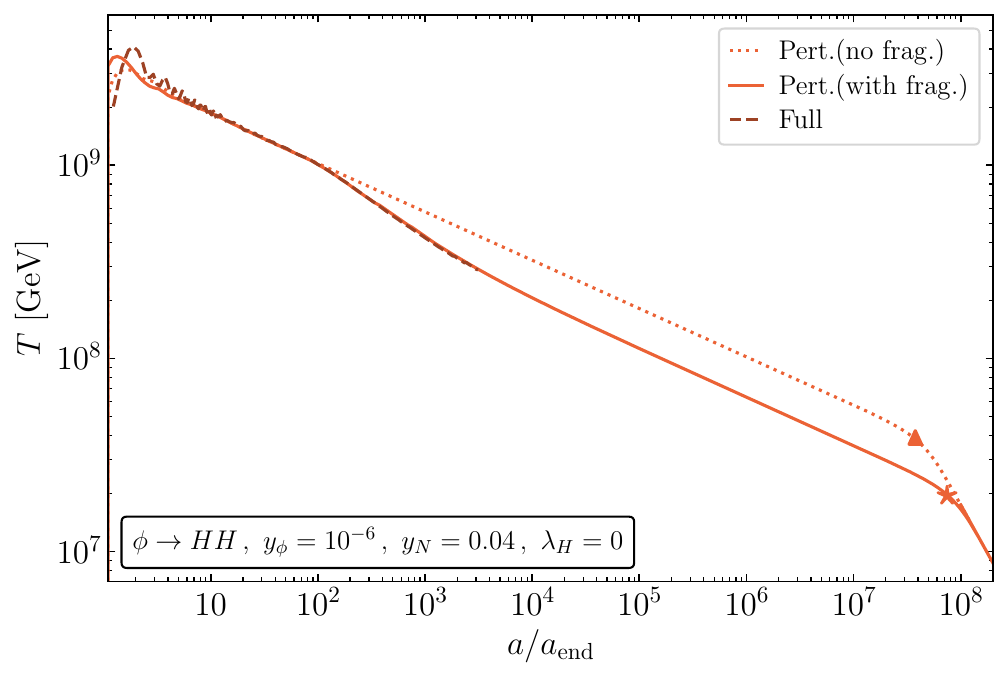}
    \includegraphics[width=0.49\textwidth]{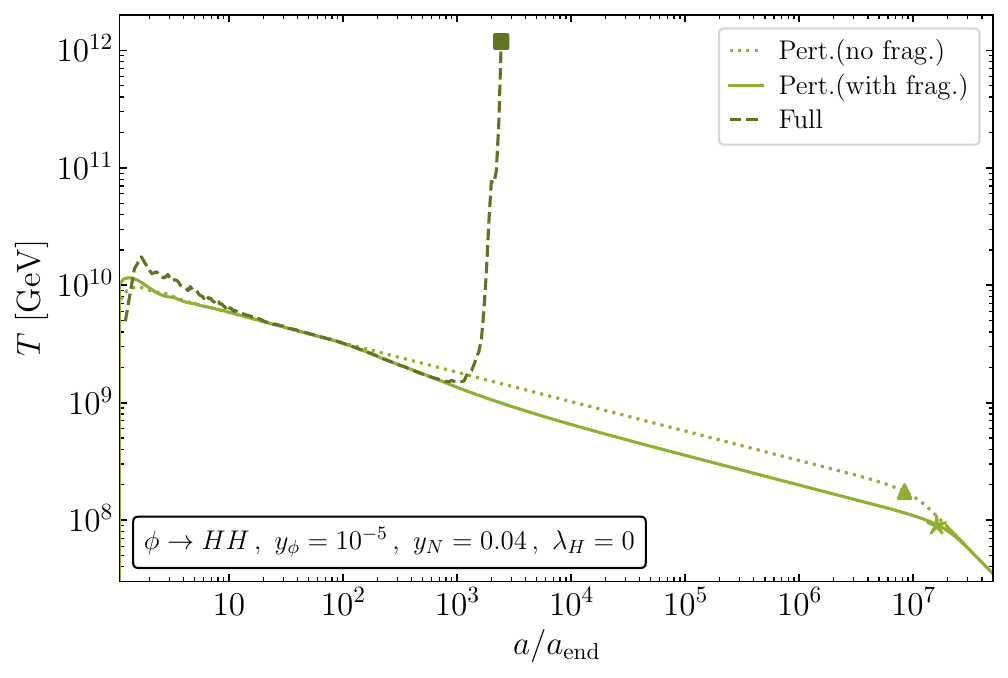}
    \includegraphics[width=0.49\textwidth]{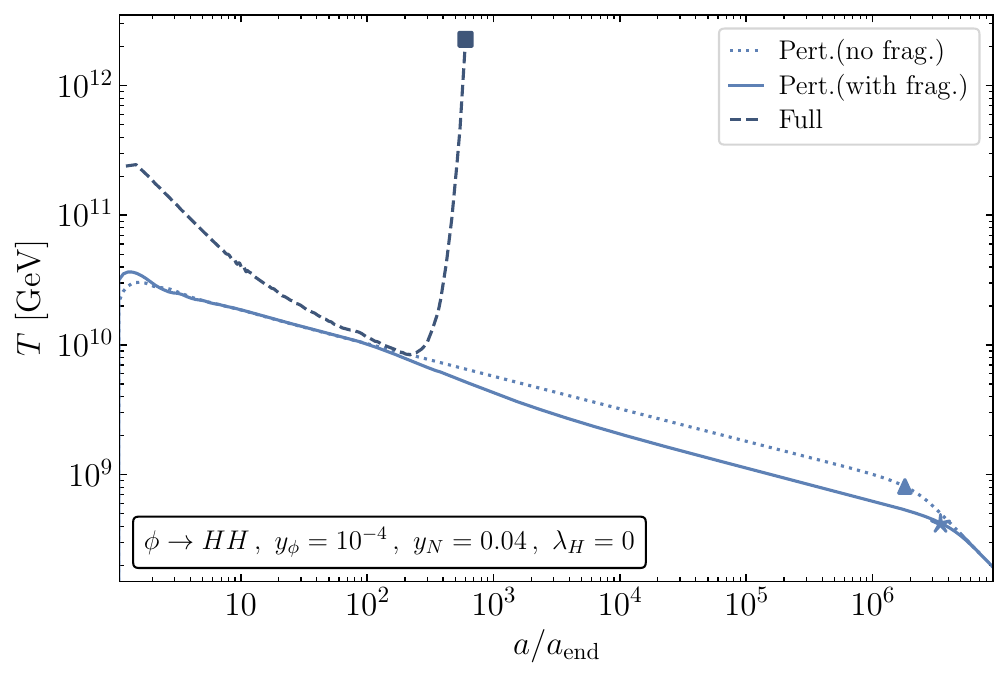}
    \includegraphics[width=0.49\textwidth]{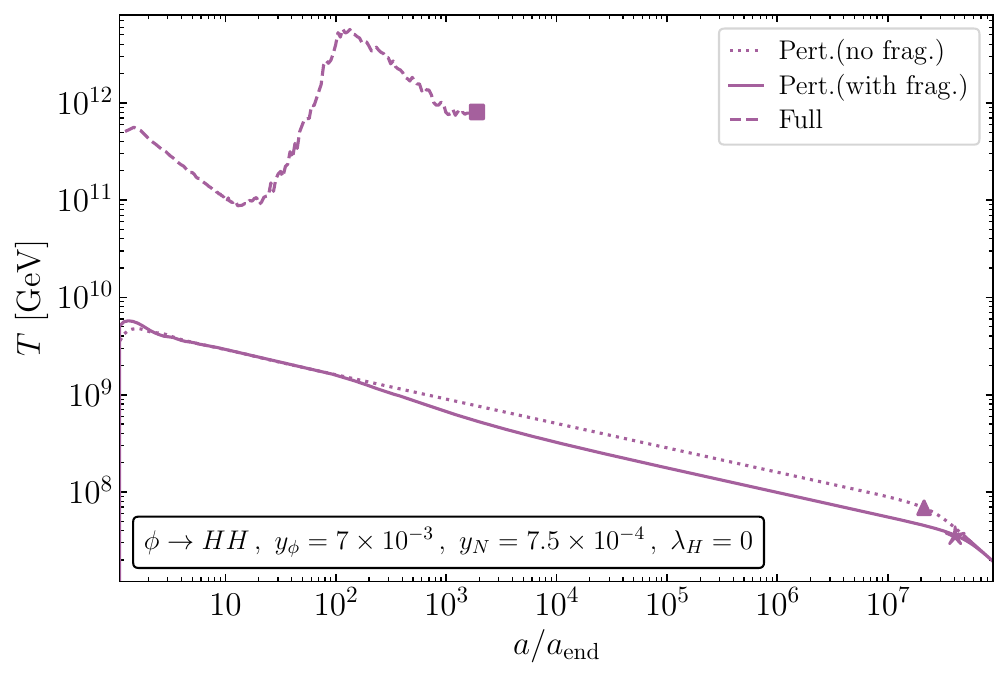}
    \caption{Estimates for the evolution of the instantaneous temperature during reheating for the radiative decay channel $\phi\rightarrow HH$, for four different values of $y_{\phi}$. In all cases we disregard the effects of the Higgs self-interaction, $\lambda_H=0$. Dotted: Perturbative approximation (\ref{eq:FB2}) in the absence of inflaton fragmentation. The triangle marks the end of reheating. Continuous: Perturbative approximation (\ref{eq:contfrag}) accounting for inflaton fragmentation. The star corresponds to $T=T_{\rm reh}$. Dashed: Solution that accounts for non-perturbative resonant effects from the oscillation of the inflaton condensate (\ref{eq:heq}), and Bose enhancement after inflaton fragmentation (\ref{eq:Boltzfull}), up to $a/a_{\rm end}\simeq 10^3$. In this case the square is located at the backreaction time, when $\rho_{H}\simeq\rho_{\phi}$.}
    \label{fig:Treh}
\end{figure*}

As pointed out in the introduction, following the analysis of~\cite{Bhusal:2025oqg}, the process with final state of two right-handed neutrinos is incapable of reheating the universe. Nevertheless, at one loop, the inflaton can decay into a final state with two Higgses, arising from the couplings required to generate the light neutrino masses in the seesaw mechanism, namely Eq.~(\ref{eq:HLN})~\cite{Garcia:2020hyo}. This decay channel, shown schematically in Fig.~\ref{fig:loop1}, can efficiently deplete the energy density of the inflaton. In the coherent oscillations regime, the decay rate can be written as
\begin{align}\notag
\Gamma_{\phi\rightarrow HH} \;=\; &\frac{y_{\phi}^2y_N^4 M_N^2}{512\pi^5 m_{\phi}}\Bigg[18\left(\frac{\omega}{m_{\phi}}\right)\\
&\quad\times \sum_{n=1}^{\infty}n|\mathcal{P}_n|^2\left|f\left(\frac{n\omega}{M_N};m_{\rm end}\right)\right|^2\Bigg]\,,
\end{align}
where the loop function $f$ is given by (see Appendix)
\beq\label{eq:loopfun}
f(x;\mu) = 3 - 2 \ln\left(\frac{M_N^2}{\mu^2}\right) + \frac{1+z}{1-z}\ln z-\frac{z}{(1-z)^2}\ln^2 z\,, 
\eeq
with
\beq
z\;=\;\frac{x\sqrt{x^2-4}-x^2}{x\sqrt{x^2-4}+x^2}\,.
\eeq
Note that we have chosen the counterterm to vanish at the scale $\mu=m_{\rm end}$. The evolution of the inflaton and radiation energy densities during reheating in the coherent regime is governed by the Friedmann-Boltzmann system
\begin{align} \label{eq:FB1}
\dot{\rho}_{\phi} + 4H\rho_{\phi} \;&=\; -\Gamma_{\phi\rightarrow HH}\rho_{\phi}\,,\\ \label{eq:FB2}
\dot{\rho}_{R} + 4H\rho_{R} \;&=\; \Gamma_{\phi\rightarrow HH}\rho_{\phi}\,,\\ \label{eq:FB3}
3H^2M_P^2 \;&=\; \rho_{\phi}+\rho_R\,,
\end{align}
where $\rho_R$ denotes the energy density in the relativistic decay products of the inflaton, in this case the Higgs particles and eventually the rest of the SM. For our model parameter choices, and assuming instantaneous thermalization, the maximum temperature of the universe after inflation ends can be estimated as 
\beq\label{eq:Tmax}
T_{\rm max}\;\simeq\; 0.21\left[\frac{y_{\phi}^2y_N^4 M_N^2 M_P \sqrt{\rho_{\rm end}}}{g_{\rm reh} m_{\rm end}}\right]^{1/4}\,.
\eeq
Ignoring the effects of fragmentation, for $a\gg a_N$ only the first logarithm in (\ref{eq:loopfun}) contributes to the amplitude. Integration of (\ref{eq:FB2}) yields $T\propto a^{-1/4}$ in this regime. The end of reheating occurs when $\rho_{\phi}=\rho_R= \rho_{\rm reh}$, or equivalently when
\begin{align}
\frac{a_{\rm reh}}{a_{\rm end}} \;\simeq\; \Bigg[\frac{\alpha_{\rho}^2y_{\phi}^2y_N^4 M_N^2 M_P}{128\sqrt{3}\pi^5 m_{\rm end}\sqrt{\rho_{\rm end}}} \ln^2\left(\frac{M_N^2}{m_{\rm end}^2}\right) \Bigg]^{-1/3}\,,
\end{align}
with 
\begin{align}\notag
T_{\rm reh} \;\simeq\; &\left(\frac{30\rho_{\rm end}}{\pi^2g_{\rm reh}}\right)^{1/4}\Bigg[\ln^2\left(\frac{M_N^2}{m_{\rm end}^2}\right)\\ \label{eq:Treh1}
&\quad\times \frac{\alpha_{\rho}^2y_{\phi}^2y_N^4 M_N^2 M_P}{128\sqrt{3}\pi^5 m_{\rm end}\sqrt{\rho_{\rm end}}}\Bigg]^{1/3}\,,
\end{align}
where
\beq
\alpha_{\rho}^2 \;\equiv\; 18\left(\frac{\omega}{m_{\phi}}\right) \sum_{n=1}^{\infty}n|\mathcal{P}_n|^2 \;\simeq\; 2.02\,.
\eeq
The dependence of the instantaneous temperature on the scale factor during reheating is shown in Fig.~\ref{fig:Treh} for four different values of the Yukawa coupling in (\ref{eq:yphinuR}), namely $y_{\phi} =\{10^{-6},10^{-5},10^{-4},7\times 10^{-3}\}$. The perturbative, no-fragmentation approximation obtained from the numerical solution of Eqs.~(\ref{eq:FB1})-(\ref{eq:FB3}) is shown as the dotted curve in each figure. For definiteness, and in order to better showcase the dependence of the reheating dynamics on $y_{\phi}$, we have fixed the value of the $N$ coupling to the Higgs to $y_N=0.04$ for the three smallest $y_{\phi}$. For this value of $y_N$ the type-I seesaw contribution
$m_\nu \simeq y_N^2 v^2/M_N \simeq 0.05\,\mathrm{eV}$ (with $v \simeq 174\,\mathrm{GeV}$)
reproduces the atmospheric mass scale $\sqrt{|\Delta m^2_{3\ell}|}$~\cite{Esteban:2024eli}, while remaining
consistent with the cosmological bound on $\sum m_\nu$~\cite{Elbers:2025vlz} without requiring cancellations
among the contributions of the heavier right-handed neutrinos. For the largest $y_{\phi}$, which corresponds to the leptogenesis value (\ref{eq:Ylepto}), we shift to $y_N=7.5\times10^{-4}$ in order to avoid a complete depletion of the inflaton prior to $a_N$, when accounting for non-perturbative resonant effects (see next section). In all four cases the instantaneous temperature associated with the decay products of the inflaton follows the analytical approximation. The maximum temperature, reached almost immediately after the end of inflation, is given by (\ref{eq:Tmax}), corresponding to $T_{\rm max}=\{3.0\times 10^9\,{\rm GeV},9.5\times 10^{9}\,{\rm GeV}, 3.0\times 10^{10}\,{\rm GeV}, 4.7\times 10^{9} \,{\rm GeV}\}$ in ascending order in $y_{\phi}$. Subsequently the temperature decreases as $T\propto a^{-1/4}$ until reheating is reached at $T_{\rm reh}=\{3.8\times 10^{7}\,{\rm GeV},1.7\times 10^8\,{\rm GeV},8.1\times 10^{8}\,{\rm GeV},7.2\times 10^{7}\,{\rm GeV}\}$, marked with the triangle in each panel and well approximated by (\ref{eq:Treh1}). We note that in all cases reheating temperatures well above the electroweak scale are predicted.\par\medskip

The previously derived estimate for the reheating temperature does not take into account the fragmentation of the inflaton. An improved approximation can be readily obtained if $a_{\rm reh}\gg a_{\rm frag}$. For inflaton particle decays, Eq.~(\ref{eq:FB2}) is replaced by~\cite{Garcia:2023eol,Garcia:2023dyf}
\beq\label{eq:contfrag}
\dot{\rho}_R +4H\rho_R \;=\; \Gamma_{\delta\phi\rightarrow HH}m_{\phi}n_{\delta\phi}\,,
\eeq
where
\beq\label{eq:gammadeltaphi}
\Gamma_{\delta\phi\rightarrow HH} \;=\; \frac{y_{\phi}^2y_N^4 M_N^2}{512\pi^5 m_{\phi}}\left|f\left(\frac{m_{\phi}}{M_N};m_{\rm end}\right)\right|^2\,.
\eeq
We note that obtaining an estimate for the reheating temperature is also straightforward in this case, as the mass of the inflaton, dependent on the leftover inflaton condensate, drops out of the computation. Up until the end of reheating $n_{\delta\phi}\simeq n_{\delta\phi,{\rm co}}(a_{\rm end}/a)^3$ and $H\simeq(\rho_{\phi}/3M_P^2)^{1/2}$. Integration of (\ref{eq:contfrag}) therefore yields 
\begin{align}
\rho_R \;\simeq \frac{y_{\phi}^2y_N^4 n_{\delta\phi,{\rm co}} M_N^2 M_P}{128\pi^5\sqrt{3\rho_{\rm end}}(a/a_{\rm end})}\ln^2\left(\frac{M_N^2}{m_{\rm end}^2}\right)\,,
\end{align}
after fragmentation. The comoving number density of inflaton particles can be immediately read from the resulting lattice computation, as shown in Fig.~\ref{fig:ndeltaphi}. Reheating is then completed when 
\beq
\frac{a_{\rm reh}}{a_{\rm end}} \;\simeq\; \left[\frac{y_{\phi}^2y_N^4 n_{\delta\phi,{\rm co}} M_N^2 M_P}{128\pi^5\sqrt{3}\rho_{\rm end}^{3/2}}\ln^2\left(\frac{M_N^2}{m_{\rm end}^2}\right)\right]^{-1/3}\,,
\eeq
with
\begin{align}\notag
T_{\rm reh} \;\simeq\; &\left(\frac{30\rho_{\rm end}}{\pi^2g_{\rm reh}}\right)^{1/4}\\ \label{eq:Trehapp2}
&\times \left[\frac{y_{\phi}^2y_N^4 n_{\delta\phi,{\rm co}} M_N^2 M_P}{128\pi^5\sqrt{3}\rho_{\rm end}^{3/2}}\ln^2\left(\frac{M_N^2}{m_{\rm end}^2}\right)\right]^{1/3}\,.
\end{align}
This improved value for the reheating temperature is nevertheless parametrically close to the ``naive'' estimate (\ref{eq:Treh1}), as is generically the case for scalar inflaton decays~\cite{Garcia:2023dyf}. Fig.~\ref{fig:Treh} shows the numerical solution to (\ref{eq:contfrag}) as the continuous, light color curves. In this case we follow the evolution of the inflaton energy density from the full lattice simulation discussed in Section~\ref{sec:fragmentation}. This originates a difference in the estimate for $T_{\rm max}$, as this temperature is reached within the first oscillation of $\phi$, during which the equation of state parameter is still evolving from its de Sitter value $w_{\phi}\simeq -1$ to the oscillation-averaged radiation value $w_{\phi}\simeq 1/3$. Nevertheless, as all panels show, very quickly the continuous curve follows the dotted one until the onset of fragmentation. After this point the particle production rate is reduced while the $\phi$-condensate is replaced in favor of free inflatons, leading to a transient rapid redshift in the temperature. Nevertheless, as discussed above, when fragmentation is completed, inflaton decay proceeds at a comparable rate as in the absence of fragmentation. The resulting reheating temperatures, marked with stars in each panel, differ only by an $\mathcal{O}(1)$ factor from those marked with triangles, with $T_{\rm reh}=\{2.0\times 10^{7}\,{\rm GeV},9.1\times 10^{7}\,{\rm GeV},4.2\times 10^{8}\,{\rm GeV},3.6\times 10^7\,{\rm GeV}\}$ in order of increasing $y_{\phi}$.


\section{Radiative preheating}\label{sec:preheating}

In the previous section we have shown that large reheating temperatures ($T_{\rm reh}\gg T_{\rm sph}$) can be generically obtained from the radiative decay of the inflaton into the Higgs. Our estimates take into account the non-perturbative production of inflaton particles due to its self-resonance. However, generically, the excitation of scalars coupled to the inflaton during the coherent oscillation regime can lead to the resonant growth of their mode functions, enhancing the corresponding production rate beyond the validity of the Boltzmann approximation. For the process depicted in Fig.~\ref{fig:loop1}, the coupling between the inflaton and the Higgs is indirect, appearing beyond tree level. Therefore, a complete study of non-perturbative particle production would require the solution of the Heisenberg system of equations for the quantum fields $\phi$, $\nu$, $N$ and $H$, a task that is beyond the scope of this work. Nevertheless, we can estimate the importance of resonant effects if we consider the effect of the non-adiabaticity of the induced Higgs mass in the growth of its mode functions.

\begin{figure}[!t]
\centering
    \includegraphics[width=0.5\columnwidth]{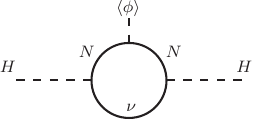}
    \caption{Inflaton-dependent correction to the Higgs self-energy.}
    \label{fig:loop2}
\end{figure}

A light scalar field that is weakly coupled to the inflaton will generically experience copious particle production during inflation, driven by the presence of a tachyonic instability for super-horizon modes~\cite{Ford:1986sy,Starobinsky:1994bd,Espinosa:2007qp,Nurmi:2015ema}. This growth will only be absent for a sufficiently heavy scalar (either from a large bare mass or a coupling-induced effective mass), or in the case of fields conformally coupled to gravity~\cite{Parker:1968mv,Parker:1969au,Garcia:2023qab,Kolb:2023ydq}. Given that our purpose is to quantify the effects of non-adiabaticity on $H$ production during reheating, we will assume in this section that the Higgs field is conformally coupled to the Ricci curvature $R$, allowing us to disregard inflationary initial conditions and therefore providing the most conservative estimate for the corresponding reheating temperatures. Writing the Higgs doublet in terms of four real scalars,
$H=\frac{1}{\sqrt{2}}\left(h_1+ih_2,\,h_3+ih_4\right)^{T}$, all of which acquire the same
effective mass, we introduce the canonically normalized field $\chi\equiv a\,h_i$ for any of
the components, which satisfies
\beq
(\partial_{\tau}^2 - \nabla^2 + a^2 m_{\rm eff}^2)\chi \;=\;0\,,
\eeq
where in the effective mass
\beq
m_{\rm eff}^2 \;=\; m_h^2 + \frac{1}{6}(1-6\xi)R + \delta m^2_{h}\,,
\eeq
we take $\xi=1/6$, and $\delta m_{h}^2$ corresponds to the time-dependent loop correction (see Fig.~\ref{fig:loop2})
\begin{align}\notag
\delta m_{h}^2 \;\simeq\; -\frac{y_N^2}{8\pi^2}\bigg[ &M_{\rm eff}^2\left( \ln\frac{M_{\rm eff}^2}{m_{\rm end}^2} -1 \right)\\ \label{eq:deltamh}
&\quad - M_{N}^2\left( \ln\frac{M_{N}^2}{m_{\rm end}^2} -1 \right)\bigg]\,,
\end{align}
where
\beq
M_{\rm eff} \;=\; M_N + y_{\phi}\phi\,.
\eeq
An expansion analogous to (\ref{eq:Xk}) leads to the dynamical equations for the mode-functions
\beq\label{eq:heq}
\chi_k'' + (k^2 + a^2 \delta m_h^2)\chi_k\;=\;0\,,
\eeq
in terms of which the Higgs energy density can be computed as
\beq\label{eq:rhoh}
\rho_{H} \;=\; \frac{4}{2(2\pi)^3a^4}\int d^3\bk\,\left|\omega_k \chi_k-i\chi_k'\right|^2\,,
\eeq
with $\omega_k^2=k^2+a^2\delta m_h^2$.\par\medskip

The aforementioned non-perturbative estimate for the Higgs energy density is valid for production from the oscillating inflaton condensate. After the onset of fragmentation, however, production from inflaton particles takes over, and the evolution must be tracked in an alternative fashion. As we discuss in detail below, for our baseline model parameters and $y_{\phi}\gtrsim 10^{-5}$, the resonant production leaves the scalar decay products with highly occupied distributions ($f_{H}>1$). For these reasons, we approximate the post-fragmentation particle production process by solving the Boltzmann equation in {\em full}, with initial conditions determined by the solution of Eq.~(\ref{eq:heq})~\cite{Bhusal:2025oqg}. The collision term for the decay process can be written as
\begin{widetext}
\begin{align} \notag
    \mathcal{C}[f_{H}]
    \;&=\; \frac{1}{2P^{0}} \int \frac{d^3 \bK}{(2\pi)^3 2K^0}
    \frac{d^3 \bP'}{(2\pi)^3 2P'^0} (2\pi)^4 \delta^{(4)}(K-P-P')
    |\mathcal{M}_{\delta\phi \to h_ih_i}|^2\\
    & \qquad\qquad  \times \left[f_{\delta\phi}(K) \left( 1 + f_H(P) + f_H(P') \right) - f_H(P) f_H(P')\right]\\[5pt] \notag
    &=\; \frac{\Gamma_{\delta\phi\rightarrow HH}\,m_{\phi}}{2|\bP| P^0} \Bigg\{ \int \frac{|\bK|\,d |\bK|}{K^0}
    f_{\delta\phi}(K) \left[ 1 + f_H(P) + f_H \left( \sqrt{(K^0-P^0)^2-m_{H}^2} \right) \right] \theta\left( 1 - \left| \frac{2K^0P^0-m_{\phi}^2}{2|\bK||\bP|} \right| \right)\\
    &\qquad\qquad\qquad\quad  - f_{H}(P)\int \frac{|\bP'|\, d |\bP'|}{P^{\prime 0}}f_{H}(P')\ \theta\left( 1 - \left| \frac{2m_{H}^2-m_{\phi}^2+2P^{\prime0}P^0}{2|\bP'||\bP|} \right|\right)\Bigg\}\,,
\end{align}
\end{widetext}
where momenta are on the mass shell (i.e.~$P^0=\sqrt{\bP^2+m_h^2+\delta m_h^2}$) and where $\Gamma_{\delta\phi\rightarrow HH}$ is given by (\ref{eq:gammadeltaphi}). Switching to comoving momentum, the corresponding Boltzmann equation can be written as 
\beq\label{eq:Boltzfull}
	\frac{d}{d t}f_{H}(p,t) \;=\; \langle \mathcal{C}[f_{H}]_{\bP\rightarrow \bp/a} \rangle\,,
\eeq
where the replacement of all physical momenta by comoving momenta is indicated in shorthand notation. The brackets indicate averaging over each period of the inflaton oscillation. The inputs
correspond to the initial condition for the PSD, which we obtain from the non-perturbative computation, and
the inflaton PSD, which we extract from the lattice runs.

\begin{figure*}[!t]
\centering
    \includegraphics[width=0.49\textwidth]{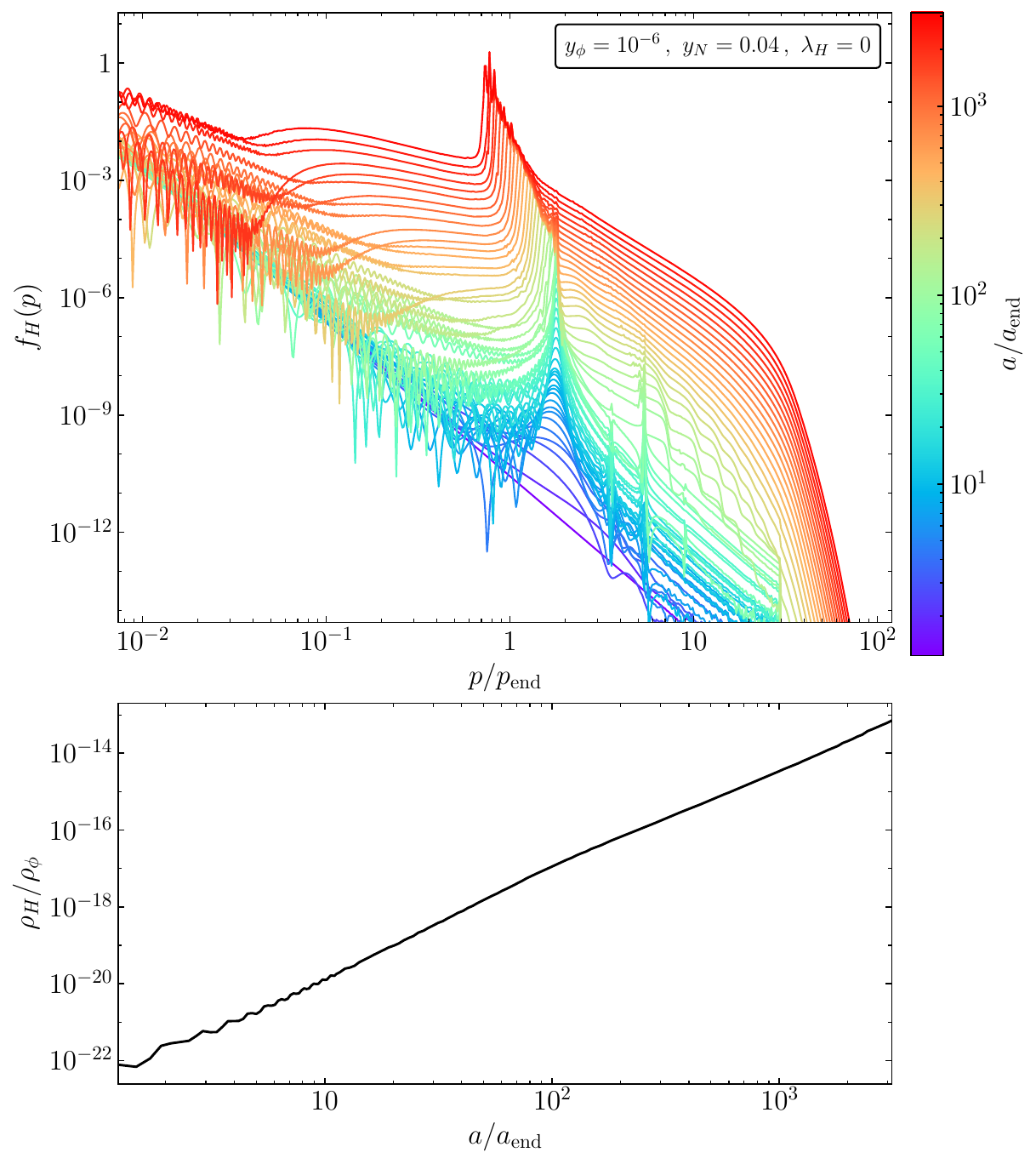}
    \includegraphics[width=0.49\textwidth]{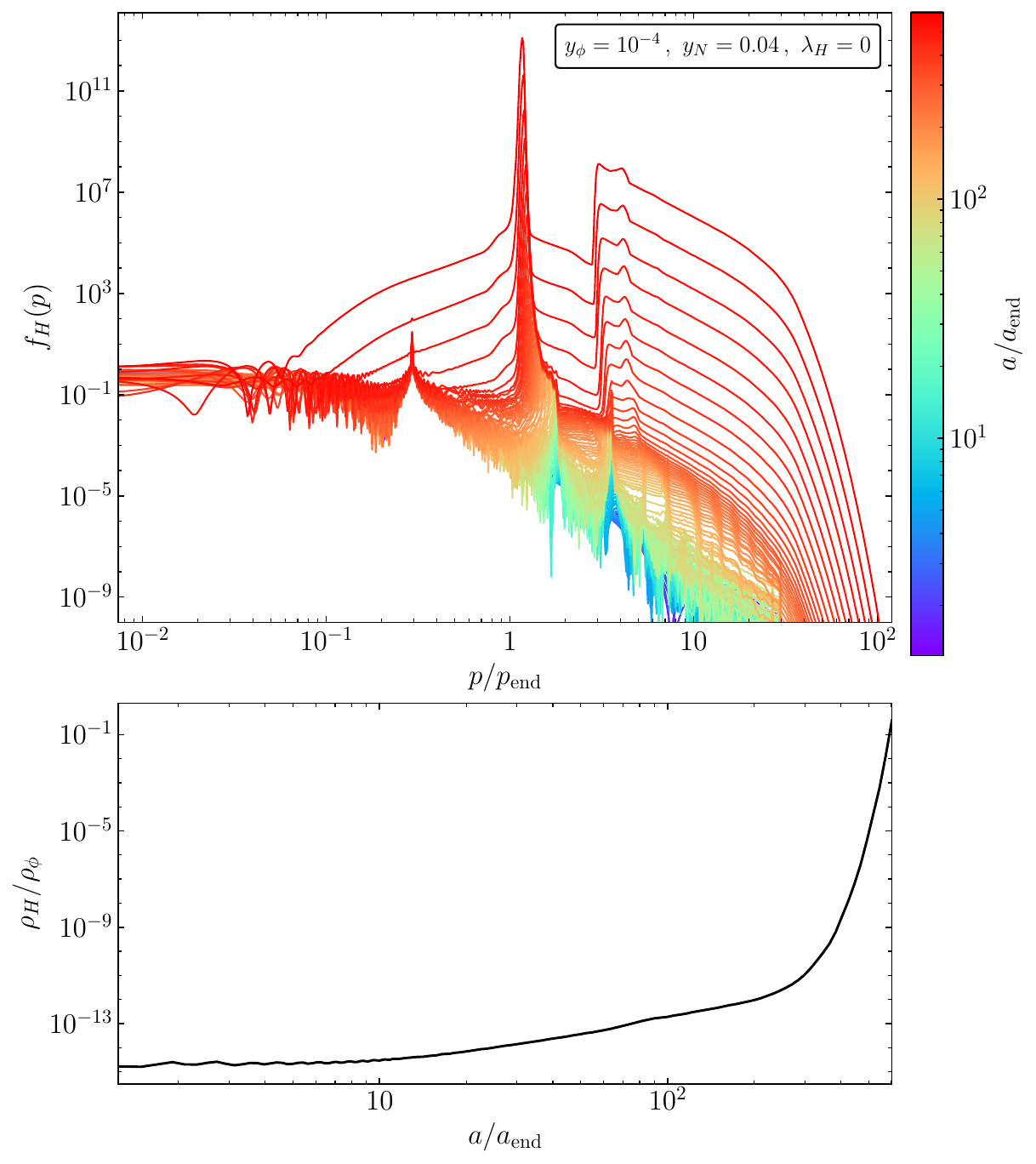}
    \caption{Top: Time evolution of the Higgs phase space distribution including contributions from condensate and free inflaton decays. Bottom: Instantaneous ratio of the Higgs and inflaton energy densities. The left panels correspond to $y_{\phi}=10^{-6}$, while the right panels to $y_{\phi}=10^{-4}$.}
    \label{fig:psds}
\end{figure*}

The results of integrating Eqs.~(\ref{eq:deltamh})-(\ref{eq:rhoh}) and (\ref{eq:Boltzfull}) for four different couplings are shown in Fig.~\ref{fig:Treh} as the dashed, dark colored curves. As we intend only to showcase the importance of bosonic enhancement effects relative to the perturbative approximations of the previous section, we evolve the system only to $a/a_{\rm end}=3\times 10^3$; the computation becomes quickly numerically challenging. Moreover, in our present analysis we disregard the presence of the Higgs self-coupling $\lambda_{H}$, which would detune the resonance and suppress the bosonic growth. We will examine this effect in subsequent work.

For the smallest coupling, $y_{\phi}=10^{-6}$, we note a good agreement with the perturbative approximation, with the only difference being a slight shift in $T_{\rm max}$. In this case the spin-zero enhancement is too weak, and the system follows the continuous curve up to the end of the numerical run. The time evolution of the Higgs PSD can be found in the left, top panel of Fig.~\ref{fig:psds}. We note that up to the final evaluation time, $\rho_{H}/\rho_{\phi}\ll 1$ and $f_H\lesssim 1$.

The second panel of Fig.~\ref{fig:Treh} shows the scale factor dependence of the instantaneous temperature for a larger coupling, $y_{\phi}=10^{-5}$. In this case, the presence of a bosonic enhancement is manifest during the first few inflaton oscillations; the instantaneous $T$ is noticeably larger than the perturbative approximation after reheating begins. While
$y_\phi|\phi|\gg M_N$, the loop-induced Higgs mass is large, depends non-linearly on $\phi$
and is partly tachyonic, so its evolution is strongly non-adiabatic. Once $y_\phi\phi_0\lesssim M_N$, the enhancement is diluted away by expansion, and for $a\gtrsim 10a_{\rm end}$ the ``full'' estimate coincides with the perturbative solution. Around $a\sim 10^3 a_{\rm end}$, however, the residual condensate triggers a narrow parametric resonance. For a quartic potential the resonance band is
fixed in comoving momentum and its strength grows as $q\propto a$, so the Higgs occupation numbers grow exponentially. In the absence of Higgs self-interactions ($\lambda_H=0$) and of backreaction on the
inflaton, we stop the evolution when $\rho_H/\rho_\phi\lesssim 1$. We identify the temperature at this instant with the reheating temperature, $T_{\rm reh}\simeq 1.2\times 10^{12}\,{\rm GeV}$. A more precise determination would require a full treatment of the inflaton-Higgs system. Moreover the inclusion of the Higgs self-interaction, gauge and top thermal masses, and Higgs decays will suppress the exponential growth of the Higgs energy density and bring the temperature estimate closer to the perturbative one.

The third panel of Fig.~\ref{fig:Treh}, corresponding to $y_{\phi}=10^{-4}$, presents a significant deviation with respect to the perturbative approximation at all scale factors. In this case the parametric resonance is triggered immediately after the onset of fragmentation, and is capable of driving the resonant growth of $\rho_H$ to a crossover temperature of $T_{\rm reh}\simeq 2.3\times 10^{12}\,{\rm GeV}$. The evolution of the Higgs PSD and the ratio $\rho_{H}/\rho_{\phi}$ can be found in the right panel of Fig.~\ref{fig:psds}. The bosonic enhancement with $f_H\gg 1$ is manifest at times when the inflaton and Higgs energy densities start becoming comparable, as shown in the bottom panel. 

For the fourth panel we take $y_{\phi}=7\times10^{-3}$ and $y_N=7.5\times10^{-4}$. In this case the non-adiabatic evolution of $\delta m_h^2$ during the first inflaton oscillations produces a Higgs population two orders of magnitude above the
perturbative estimate, which then redshifts almost freely. For $a\gtrsim 20\,a_{\rm end}$ the
parametric resonance is manifest, but it is terminated at $a\simeq a_{\rm frag}$, as the condensate is depleted by fragmentation. Afterwards the Higgs
occupation numbers remain large, $f_H\gg1$, and the decays of free inflatons are strongly
Bose enhanced. The resulting injection of energy slows down the redshift of the Higgs energy
density, and the crossover
$\rho_H\simeq\rho_\phi$ is reached at $a\simeq 2\times10^3\,a_{\rm end}$, with
$T_{\rm reh}\simeq 8\times10^{11}\,{\rm GeV}$. We note that the value of $y_{\phi}$ leads to the saturation of the baryon asymmetry (for $\epsilon\sim 10^{-5}$, see Eq.~(\ref{eq:Ylepto})). Nevertheless, as $T_{\rm reh}\sim M_N$, thermal production of $N$ and the washout of the asymmetry could no longer be neglected, and
the non-thermal estimate of Section~\ref{sec:leptogenesis} would in principle not apply. We expect this not to be an issue in a more complete computation as Higgs self-interactions, decays and thermal effects would suppress the Bose enhancement and bring the instantaneous temperature closer to the perturbative estimate.

\section{Conclusion}\label{sec:conclusions}

The realization of inflation in scenarios beyond the Standard Model generically requires
the introduction of a variety of couplings if one expects not only to reheat the universe
above the BBN scale, but also to explain the origin of the primordial baryon asymmetry and,
possibly, of the dark matter relic abundance. This proliferation of couplings, together with
the loss of memory of initial conditions that thermalization entails, limits the predictive
power of most reheating scenarios. In this work we have explored the opposite limit: a minimal
extension of the SM in which a single-field inflationary sector, with a quartic E-model
potential, couples to the visible sector exclusively through a Yukawa interaction with
right-handed neutrinos. We have shown that this construction can simultaneously match the CMB
measurements of the primordial spectrum, generate the observed baryon asymmetry through
non-thermal leptogenesis, and reheat the universe at temperatures well above the electroweak scale through radiative processes.

The quartic minimum of the potential fixes the post-inflationary expansion history to be
radiation-like, removing the usual uncertainty in the number of $e$-folds and thus in the
prediction for $n_s$. This simplicity does not come without a price, as the inflaton self-interaction fragments the condensate at $a\simeq 130\,a_{\rm end}$. After this point reheating must proceed through the decays of free inflaton quanta. For our benchmark value of the lightest right-handed neutrino mass, $M_N=10^{12}\,{\rm GeV}$, production of RHNs from inflaton decays is completed before fragmentation. Extending previously known results~\cite{Garcia:2026ulw} we have not only estimated the RHN abundance in the Boltzmann approximation, but we have also computed it by solving the Dirac equation in the oscillating background. This improved analysis shows that the perturbative approximation has a narrow range of validity, $10^{-7}\lesssim y_{\phi}\lesssim 10^{-6}$. Below it, gravitational production from the end of inflation dominates the final number density, while above it Pauli blocking can suppress the final abundance by up to three orders of magnitude for $y_\phi\gtrsim 10^{-2}$. The produced RHNs decay after fragmentation and before sphaleron freeze-out for a broad range of Yukawa couplings to the Higgs and leptons, $y_N$, resulting in a baryon asymmetry that is insensitive to the details of reheating, depending only on the comoving abundance of RHNs and the $CP$-violating parameter $\epsilon$. For fixed $\epsilon$, the non-perturbative abundance shifts the inflaton coupling required to reproduce the observed asymmetry by an order of magnitude relative to the perturbative estimate.

Reheating cannot be achieved through the tree-level production of $N$, which is kinematically blocked once $m_\phi<2M_N$. Nevertheless, the same Yukawa couplings that enable leptogenesis provide, at one loop, the bosonic decay channel $\phi\to HH$. We
have computed the corresponding rate for arbitrary inflaton and right-handed neutrino masses,
and shown that, unlike the fermionic channel, it remains efficient after inflaton fragmentation.
Fixing $y_N$ by the atmospheric neutrino mass scale, we find reheating temperatures
$T_{\rm reh}\simeq 2\times10^{7}$--$4\times10^{8}\,{\rm GeV}$ for
$y_\phi=10^{-6}$--$10^{-4}$, within an $\mathcal{O}(1)$ factor of the estimates that
neglect fragmentation, and well above $T_{\rm sph}$.

Beyond the perturbative picture, the inflaton-dependent Higgs mass induced by the
right-handed neutrino loop leads to a radiative preheating stage. Shortly after the
end of inflation, while $y_\phi|\phi|\gg M_N$, the evolution of this mass is strongly
non-adiabatic and enhances Higgs production. At later times, the residual condensate drives
a narrow parametric resonance through the loop-induced trilinear coupling; for a quartic
potential the resonance band is fixed in comoving momentum and its strength grows with the
scale factor, so the Higgs occupation numbers grow exponentially. For $y_\phi\gtrsim 10^{-5}$
this resonance, coupled to the Bose enhancement of free inflaton decays after fragmentation, can deplete a significant fraction of the inflaton energy, an effect missed by the perturbative description.

For the inflaton coupling required by leptogenesis, $y_{\phi}\simeq 7\times 10^{-3}$, the bosonic enhancement can raise the crossover
temperature up to $T_{\rm reh}\sim M_N$, in which case thermal production and washout of the
asymmetry must be taken into account. This result, however, depends also on the value of the $HLN$ Yukawa coupling, which we took to be $y_N=7.5\times 10^{-4}$ but which can be further lowered to temper the parametric resonance. There is also further room for improvement. Despite the fact that we have analyzed the reheating stage combining non-perturbative and full Boltzmann tools, we have neglected several important effects: the Higgs self-interaction, gauge and top-Yukawa thermal masses, and Higgs decays. These effects are also expected to bring the full estimates for temperatures closer to the perturbative values. Moreover, the negative running of $\lambda_H$ at high scales raises the additional question of whether the parametric resonance can destabilize the electroweak vacuum. We leave these questions for future work.

\begin{acknowledgments}
IECM, JCNA and MAGG are supported by the DGAPA-PAPIIT grant IA100525 at UNAM, and a C\'atedra Marcos Moshinsky. 
MK acknowledges financial support through the DGAPA-PAPIIT grant IA103126 at UNAM, and the SECIHTI 
``Ciencia B\'asica y de Frontera'' grant CBF-2025-I-615.
This work was in part made possible by Institut Pascal at Université Paris-Saclay with the support of the program “Investissements d’avenir” ANR-11-IDEX-0003-01, the P2I axis of the Graduate School of Physics of Université Paris-Saclay, as well as the CNRS-IRP project UCMN, IJCLab, CEA and ACME.
\end{acknowledgments}

\addcontentsline{toc}{section}{References}
\bibliographystyle{utphys}
\bibliography{references} 

\clearpage
\onecolumngrid
\appendix
\section{Two-particle decay amplitude for $\phi\to HH$}
\label{app:decay}
In this appendix we derive the loop function $f$ of Eq.~(\ref{eq:loopfun}),
which controls the radiative decay $\phi\to HH$ shown in Fig.~\ref{fig:loop1}.
Instead of evaluating the loop integrals in the decay amplitude directly with
Feynman parameters, we use the method of differential equations~\cite{Kotikov:1990kg, Remiddi:1997ny, Gehrmann:1999as}. 

We start by defining an \textit{integral family}, i.e. a set of integrals with
the same propagators but arbitrary integer powers $\nu_i$. Working in
dimensional regularization using $d=4-2\ep$ we define
\begin{equation}
 I(\nu_1,\nu_2,\nu_3) = \left(\frac{\mu^2 e^{\gamma_E}}{4\pi}\right)^\ep 
 \int \frac{d^d\ell}{(2\pi)^d}\frac{1}{\rho_1^{\nu_1}\rho_2^{\nu_2}\rho_3^{\nu_3}}\;,
\end{equation}
with $\rho_1 = (\ell+p_1)^2 - m^2$, $\rho_2 = (\ell-p_2)^2 - m^2$ and
$\rho_3 = \ell^2$. The external momenta fulfill $p_1^2=p_2^2=0$ and
$(p_1+p_2)^2=s$.  In the triangle of Fig.~\ref{fig:loop1}, $p_1$ and $p_2$ are
the momenta of the (massless) final-state Higgs bosons, $\sqrt{s}$ is the
invariant mass of the inflaton, and $m=M_N$ is the mass of the two
heavy-neutrino propagators. The prefactor $(\mu^2e^{\gamma_E}/4\pi)^\ep$
removes the $\gamma_E$ and $\log 4\pi$ terms that would otherwise accompany
every pole in $\ep$. As a consequence, the results below are directly in the
$\overline{\rm MS}$ scheme at the renormalization scale $\mu$. Every integral
in the amplitude belongs to this family. Most importantly however, by using
integration-by-parts (IBP) identities~\cite{Chetyrkin:1981qh,Tkachov:1981wb,Laporta:2000dsw} one can relate all integrals in this
family to a small number of \textit{master integrals}. 

We now construct differential equations for the master integrals. The
$m^2$-derivative acts directly on the massive propagators. The $s$-derivative
is obtained from a derivative with respect to the external momentum $p_1$, and
one finds
\begin{equation}
 \frac{\partial}{\partial s} = \frac{1}{s}p_1^\mu \frac{\partial}{\partial p_1^\mu}\;,
\end{equation}
which acts only on $\rho_1$ through
\begin{equation}
s\frac{\partial\rho_1}{\partial s} = p_1^\mu\frac{\partial\rho_1}{\partial p_1^\mu} = 
2p_1\cdot(\ell+p_1) = 2\ell\cdot p_1 = \rho_1 - \rho_3 + m^2\;.
\end{equation}
For an arbitrary integral of the family we obtain
\begin{align}
 \frac{d}{dm^2}I(\nu_1,\nu_2,\nu_3) &= \nu_1~I(\nu_1+1,\nu_2,\nu_3) + \nu_2~I(\nu_1,\nu_2+1,\nu_3)\;,\\
 \frac{d}{ds}I(\nu_1,\nu_2,\nu_3) &= -\frac{\nu_1}{s}\big[I(\nu_1,\nu_2,\nu_3) - I(\nu_1+1,\nu_2,\nu_3-1) + m^2I(\nu_1+1,\nu_2,\nu_3)\big]\;.
\end{align}
The IBP reduction reveals that the family has three master integrals: the
tadpole $I(1,0,0)$, the bubble $I(2,1,0)$ and the triangle integral $I(1,1,1)$.
Their normalization is a choice, and we choose the basis
\begin{equation}
 I_1 = \frac{\ep(1-\ep)}{m^2}I(1,0,0)\;, \qquad
 I_2 = \ep\sqrt{s(s-4m^2)}I(2,1,0)\;, \qquad
 I_3 = \ep^2sI(1,1,1)\;.
\end{equation}
The prefactors are chosen for two reasons. First, all three $I_i$ are
dimensionless up to an overall factor $(m^2)^{-\ep}$, and their
$\ep$-expansions start at $\mathcal{O}(\ep^0)$: the powers of $\ep$ compensate
the UV pole of the tadpole and the explicit factors of $\ep$ appearing in the
reduction. Second, the square root $\sqrt{s(s-4m^2)}$ is the \emph{leading
singularity} of the bubble integral, i.e.\ the factor that the bubble is
naturally proportional to. Dividing it out is what brings the system into
canonical form~\cite{Henn:2013pwa}.

For our choice of basis, $\vec{I} = \{I_1, I_2, I_3\}$, we obtain the following
differential equations
\begin{equation}
 \frac{d}{dm^2}\vec{I} = \ep B_m \vec{I}\;, \qquad \frac{d}{ds}\vec{I} = \ep B_s \vec{I}\;,
\end{equation}
with
\begin{equation}
 B_m = \begin{pmatrix}
     - \frac{1}{m^2} & 0 & 0 \\
     - \frac{s}{m^2\sqrt{s(s-4m^2)}} & \frac{4}{s-4m^2} & 0 \\
     0 & \frac{-2s}{m^2\sqrt{s(s-4m^2)}} & \frac{-2}{m^2}
 \end{pmatrix}\;, \qquad
 B_s = \begin{pmatrix}
     0 & 0 & 0 \\
     \frac{1}{\sqrt{s(s-4m^2)}} & \frac{-1}{s-4m^2} & 0 \\
     0 & \frac{2}{\sqrt{s(s-4m^2)}} & \frac{1}{s}
 \end{pmatrix}\;.
\end{equation}
We would like to comment on two features of this system of differential
equations. First, the matrices are lower triangular. Hence $I_1$ obeys a closed
equation, the inhomogeneous part of $I_2$ is only given by $I_1$, and for $I_3$
only by $I_2$. The integrals can therefore be solved one after the other, in
order of increasing complexity. Second, $\ep$ factorizes completely.  The
price is that the matrices contain the square root $\sqrt{s(s-4m^2)}$, which
would make direct integration in $s$ cumbersome.

To remove the square root, we switch to the variable $x$, defined by
\begin{equation}
 s = -m^2\frac{(1-x)^2}{x}\; 
 \Rightarrow \left(\frac{\partial s}{\partial x}\right)_{m^2} = m^2\frac{1-x^2}{x^2}\;, \qquad 
 \left(\frac{\partial s}{\partial m^2}\right)_{x} = -\frac{(1-x)^2}{x}\;.
\end{equation}
With this parametrization the square root becomes rational,
\begin{equation}
 s-4m^2 = -m^2\frac{(1+x)^2}{x}\;, \qquad \sqrt{s(s-4m^2)} = m^2\,\frac{1-x^2}{x}\;,
\end{equation}
so every entry of the differential equation becomes a rational function of $x$.
Using the chain rule to rewrite the differential as
\begin{equation}
 ds = \left(\frac{\partial s}{\partial m^2}\right)_x dm^2 + \left(\frac{\partial s}{\partial x}\right)_{m^2} dx\;,
\end{equation}
the total differential becomes
\begin{equation}
\begin{split}
 d\vec{I} &= \ep\Big[B_{m}dm^2 + B_sds\Big]\vec{I} = \ep\Big[A_m dm^2 + A_x dx \Big]\vec{I}\;,
\end{split}
\end{equation}
with
\begin{equation}
 A_m = \begin{pmatrix}
     - \frac{1}{m^2} & 0 & 0 \\
     0 & - \frac{1}{m^2} & 0  \\
     0 & 0 &- \frac{1}{m^2}
 \end{pmatrix}\;, \qquad
 A_{x} = \frac{1}{x}\begin{pmatrix}
     0 & 0 & 0 \\
     1 & 1 & 0 \\
     0 & 2 & -1
 \end{pmatrix} + \frac{1}{1+x}\begin{pmatrix}
     0 & 0 & 0 \\
     0 & -2 & 0 \\
     0 & 0 & 0
 \end{pmatrix}+ \frac{1}{1-x}\begin{pmatrix}
     0 & 0 & 0 \\
     0 & 0 & 0 \\
     0 & 0 & -2
 \end{pmatrix}\;.
\end{equation}
The simple form of $A_m$ follows from dimensional analysis. At fixed $x$, $m^2$
is the only dimensionful scale, and each $I_i$ is proportional to
$(m^2/\mu^2)^{-\ep}$, so that $\partial I_i/\partial m^2 = -\ep\, I_i/m^2$. All
the non-trivial kinematic dependence is therefore contained in $A_x$.

The singularities of $A_x$ are only simple poles at $x=0,\pm1$, which allows us
to rewrite the differential equation in $d\log$ form according to
\begin{equation}
 d\vec{I} = \ep \sum_{i=1}^4 M_i d\log(\omega_i) \vec{I}\;,
\end{equation}
with $\vec{\omega} = \{m^2,x,1+x,1-x\}$ and
\begin{equation}
 M_1 = \begin{pmatrix}
    -1 & 0 & 0 \\
    0 & -1 & 0 \\
    0 & 0 & -1
 \end{pmatrix}\;,\quad
M_2 = \begin{pmatrix}
     0 & 0 & 0 \\
     1 & 1 & 0 \\
     0 & 2 & -1
 \end{pmatrix}\;,\quad
M_3 = \begin{pmatrix}
     0 & 0 & 0 \\
     0 & -2 & 0 \\
     0 & 0 & 0
 \end{pmatrix}\;,\quad
M_4 = \begin{pmatrix}
     0 & 0 & 0 \\
     0 & 0 & 0 \\
     0 & 0 & 2
 \end{pmatrix}\;.
\end{equation}
The set $\vec{\omega}$ is called the \emph{alphabet} of the problem. To solve
the system we expand each master integral in $\ep$,
\begin{equation}
 \vec{I} = \sum_{k\ge0}\ep^k\,\vec{I}^{(k)}\;,
 \qquad\Rightarrow\qquad
 d\vec{I}^{(0)} = 0\;, \qquad
 d\vec{I}^{(k)} = \sum_{i=1}^4 M_i\, d\log(\omega_i)\, \vec{I}^{(k-1)}\;.
\end{equation}
The leading coefficients $\vec{I}^{(0)}$ are therefore constants. Each higher
order is obtained from the previous one by integrating a $d\log$, up to an
integration constant. Since we start from constants, $\vec{I}^{(k)}$ is an
iterated integral of $k$ $d\log$'s, i.e.\ a combination of (multiple)
polylogarithms of \emph{weight} $k$, where $\log$ has weight one, while
$\log^2$, $\mathrm{Li}_2$ and $\pi^2$ have weight two, and so on. This
uniform-weight property is a useful check of the results below.

Let us now start computing the individual master integrals.

\subsection{Tadpole Integral}
$I_1$ is a single-scale integral. Its differential equation, $dI_1/dm^2=-\ep
I_1/m^2$, only fixes the scaling $I_1\propto(m^2)^{-\ep}$ and not the
normalization, therefore we compute it by direct integration. In closed form,
we obtain
\begin{equation}
 I_1 = \frac{i}{(4\pi)^2}\,e^{\gamma_E\ep}\,\Gamma(1+\ep)\left(\frac{m^2}{\mu^2}\right)^{-\ep}\;.
\end{equation}
Expanding $e^{\gamma_E\ep}\Gamma(1+\ep)=1+\frac{\pi^2}{12}\ep^2+\mathcal{O}(\ep^3)$, we obtain
\begin{equation}
 I_1 = \frac{i}{(4\pi)^2}\left[1 - \ep\log\left(\frac{m^2}{\mu^2}\right) + \ep^2\left(\frac{\pi^2}{12} + \frac{1}{2}\log^2\left(\frac{m^2}{\mu^2}\right)\right) + \mathcal{O}(\ep^3)\right]\;.
\end{equation}
Each order has uniform weight, as anticipated: $I_1^{(0)}=i/(4\pi)^2$ has
weight zero, the $\mathcal{O}(\ep)$ term has weight one, and the
$\mathcal{O}(\ep^2)$ term has weight two.

\subsection{Bubble Integral}
For $I_2$ we write
\begin{equation}
 I_2(x,m^2) = I_2^{(0)} + \ep I_2^{(1)}(x,m^2) + \ep^2 I_2^{(2)}(x,m^2) + \mathcal{O}(\ep^3)\;,
\end{equation}
and we note that the differential equation for $I_2$ only has poles at $x\to 0$
and $x\to -1$.  Therefore, we can use $x\to 1$, i.e. $s\to 0$ as a boundary
point. The integral vanishes there to all orders in $\ep$ because of the
prefactor $\sqrt{s(s-4m^2)}$, since $I(2,1,0)$ itself is finite at $s=0$.

At first order in $\ep$, the differential equations read
\begin{equation}
 \frac{dI_2^{(1)}}{dx} = \left[\frac{1}{x} -\frac{2}{1+x}\right]I_2^{(0)} + \frac{1}{x}I_1^{(0)}\;, \qquad
 \frac{dI_2^{(1)}}{dm^2} = -\frac{1}{m^2}I_2^{(0)}\;.
\end{equation}
The solution of the first differential equation is obtained by direct integration
\begin{equation}
 I_2^{(1)}(x,m^2) = \big[\log(x) -2\log(1+x)\big]I_2^{(0)} + \log(x)I_1^{(0)} + g(m^2)\;,
\end{equation}
where $g(m^2)$ is the boundary constant for the $x$-derivative. Plugging this
into the second differential equation we find
\begin{equation}
 g(m^2) = -\log(m^2)I_2^{(0)} + \tilde{g}\;,
\end{equation}
where $\tilde{g}$ is an overall constant. Let us now evaluate the boundary condition:
\begin{equation}
 \lim_{x\to 1} I_2^{(1)}(x,m^2) = \big[-2\log(2) -\log(m^2)\big]I_2^{(0)} + \tilde{g} \stackrel{!}{=} 0\;,
\end{equation}
from which we find $I_2^{(0)} = 0$ and $\tilde{g}=0$, since the condition must
hold for every value of $m^2$. Therefore,
\begin{equation}
 I_2^{(1)}(x,m^2) = \log(x)I_1^{(0)} = \frac{i}{(4\pi)^2}\log(x)\;.
\end{equation}
At second order the procedure is identical, with the lower-order results now
acting as inhomogeneities:
\begin{equation}
 \frac{dI_2^{(2)}}{dx} = \left[\frac{1}{x} -\frac{2}{1+x}\right]I_2^{(1)} + \frac{1}{x}I_1^{(1)}
 = \frac{i}{(4\pi)^2}\left[\frac{\log x}{x} - \frac{2\log x}{1+x} - \frac{1}{x}\log\left(\frac{m^2}{\mu^2}\right)\right]\;.
\end{equation}
The only non-elementary integral is $\int dx\,\log x/(1+x) = \log x\log(1+x) +
\mathrm{Li}_2(-x)$. Integrating gives
\begin{equation}
 I_2^{(2)}(x,m^2) = \frac{i}{(4\pi)^2}\left[\frac{1}{2}\log^2(x)-2\log(x)\log(1+x) -2\textrm{Li}_2(-x) 
  - \log(x)\log\left(\frac{m^2}{\mu^2}\right) \right]+ g(m^2)\;.
\end{equation}
After checking the $m^2$-derivative we find that $g(m^2)$ reduces to an overall
constant $\tilde{g}$. So now again we can impose the boundary condition,
using $\mathrm{Li}_2(-1)=-\pi^2/12$:
\begin{equation}
 \lim_{x\to 1} I_2^{(2)}(x,m^2) = \frac{i}{(4\pi)^2}\frac{\pi^2}{6} + \tilde{g} \stackrel{!}{=} 0\;.
\end{equation}
Thus we have
\begin{equation}
 I_2^{(2)}(x,m^2) = \frac{i}{(4\pi)^2}\left[\frac{1}{2}\log^2(x)-2\log(x)\log(1+x) -2\textrm{Li}_2(-x) - \log(x)\log\left(\frac{m^2}{\mu^2}\right) - \frac{\pi^2}{6}\right]\;.
\end{equation}
Every term in $I_2^{(2)}$ has weight two, in agreement with the general
structure discussed above.

\subsection{Triangle Integral}
The triangle $I(1,1,1)$ is finite in $d=4$. It is UV finite by power counting,
and it has no IR divergence because the massless propagator $\rho_3$ is flanked
by the off-shell massive propagators $\rho_{1,2}$. Hence $I_3=\ep^2
s\,I(1,1,1)$ starts at $\mathcal{O}(\ep^2)$, i.e.\ $I_3^{(0)}=I_3^{(1)}=0$, and
it vanishes at $x=1$ ($s=0$) to all orders. At first order in $\ep$, the equations read
\begin{equation}
 \frac{dI_3^{(1)}}{dx} = -\left[\frac{1}{x} +\frac{2}{1-x}\right]I_3^{(0)} + \frac{2}{x}I_2^{(0)}\;, \qquad
 \frac{dI_3^{(1)}}{dm^2} = -\frac{1}{m^2}I_3^{(0)}\;.
\end{equation}
Since $I_3^{(0)}=I_2^{(0)}=0$, the right-hand side vanishes and $I_3^{(1)}$ is
a constant, which is zero by the boundary condition. At second order the only
source is $I_2^{(1)}$,
\begin{equation}
 \frac{dI_3^{(2)}}{dx} = \frac{2}{x}I_2^{(1)} = \frac{i}{(4\pi)^2}\,\frac{2\log x}{x}\;,
\end{equation}
and we find by integration
\begin{equation}
 I_3^{(2)}(x,m^2) = \frac{i}{(4\pi)^2}\log^2(x)\;.
\end{equation}
The integration constant vanishes because $\log^2(1)=0$.

\subsection{Analytic continuation}
The results above were derived in the Euclidean region $s<0$, i.e.\ $0<x<1$,
where all logarithms and dilogarithms are real. To use them for $s>0$ we have
to specify how $x$ is analytically continued. The parametrization can be
written as $x+1/x=2-s/m^2$, so $x$ and $1/x$ always describe the same $s$. The
root with $0<x<1$ for $s<0$ is
\begin{equation}\label{eq:xofs}
 x = \frac{\sqrt{4m^2-s}-\sqrt{-s}}{\sqrt{4m^2-s}+\sqrt{-s}}\;,\qquad s\to s+i0^+\;,
\end{equation}
where the square roots are taken on the principal branch and the Feynman
prescription selects the physical sheet. The infinitesimal imaginary part of
$s$ determines the value of $x$ for all real $s>0$:

\begin{description}
\item[Below threshold, $0<s<4m^2$]
Here $\sqrt{4m^2-s} > 0$ and $\sqrt{-s-i0}=-i\sqrt{s}$, and $x$ lies on the
unit circle,
\begin{equation}
 x = e^{i\theta}\;,\qquad 0<\theta<\pi\;.
\end{equation}
Then $\log x = i\theta$ without ambiguity, and neither $1+x$ nor $-x$ reaches the branch cuts of $\log(1+x)$ and $\mathrm{Li}_2(-x)$.

\item[Above threshold, $s>4m^2$]
Now also $\sqrt{4m^2-s-i0}=-i\sqrt{s-4m^2}$. With $\beta=\sqrt{1-4m^2/s}$ this
gives
\begin{equation}
 x = -\frac{1-\beta}{1+\beta}+i0\;,\qquad \log x = \ln\frac{1-\beta}{1+\beta}+i\pi\;.
\end{equation}
The sign of the $i0$ follows from $dx/ds>0$, so that $\mathrm{Im}\,s>0$ implies
$\mathrm{Im}\,x>0$. It is also continuous with the region below threshold: as
$s$ increases from $0$ to $4m^2$, $x$ runs along the upper unit circle from $1$
to $-1$, and then along the negative real axis towards $0$. The functions
$\log(1+x)$ and $\mathrm{Li}_2(-x)$ remain real. 
\end{description}
\subsection{Decay amplitude}
Finally, we reduce the numerator of the diagram of Fig.~\ref{fig:loop1} to the
master integrals. The amplitude reads
\begin{align}
 \mathcal{A}(\phi\to HH) &= 2m \left(\frac{\mu^2 e^{\gamma_E}}{4\pi}\right)^\ep \int \frac{d^d\ell}{(2\pi)^d} \frac{2\ell^2 + \ell\cdot p_1 - \ell\cdot p_2}{\rho_1\rho_2\rho_3}\;,
\end{align}
which can be mapped into the integral family by using
\begin{equation}
 \ell^2 = \rho_3\;, \quad \ell\cdot p_1 = \frac{1}{2}(\rho_1-\rho_3+m^2)\;, \quad \ell\cdot p_2 = \frac{1}{2}(\rho_3-\rho_2-m^2)\;.
\end{equation}
We obtain
\begin{align}
 \mathcal{A}(\phi\to HH) &= m\Big[ I(0,1,1) + I(1,0,1) + 2I(1,1,0) + 2m^2I(1,1,1)\Big] \\
 &= m\left[ \frac{2(2-3\ep)}{1-2\ep}\frac{I(1,0,0)}{m^2} -  \frac{2(s-4m^2)}{1-2\ep}I(2,1,0) + 2m^2I(1,1,1)\right] \\
 &= m\left[ \frac{2(2-3\ep)I_1(m^2)}{(1-2\ep)(1-\ep)\ep} - \frac{2(s-4m^2)I_2(s,m^2)}{(1-2\ep)\ep\sqrt{s(s-4m^2)}} + \frac{2m^2I_3(s,m^2)}{\ep^2 s}\right] \\
  &= \frac{i}{(4\pi)^2}\bigg[\left(6+\frac{4}{\epsilon}\right)m - 4m\log\left(\frac{m^2}{\mu^2}\right) + 2m \frac{1+x}{1-x}\log(x) -\frac{2mx}{(1-x)^2}\log^2(x)\bigg] + \mathcal{O}(\ep)\;.
\end{align}
The $1/\ep$ pole is a UV divergence and is removed by the counterterm. After
subtracting it, $\mathcal{A}/(2m)$ is the loop function $f$ of
Eq.~(\ref{eq:loopfun}), up to the overall factor $i/(4\pi)^2$.

\section{Inflaton contribution to the Higgs self-energy}
\label{app:selfenergy}
In this appendix we compute the loop of Fig.~\ref{fig:loop2}, the
inflaton-dependent correction to the Higgs self-energy that enters the
effective mass $\delta m_h^2$ of Eq.~(\ref{eq:deltamh}). We follow the same
steps as in Appendix~\ref{app:decay}. The topology is simpler than the triangle
there: a two-point function with one massless propagator and one massive
propagator, at Higgs momentum $p$ with $p^2=s$. The integral family is
\begin{equation}
 I(\nu_1,\nu_2) = \left(\frac{\mu^2 e^{\gamma_E}}{4\pi}\right)^\ep \int \frac{d^d\ell}{(2\pi)^d}
 \frac{1}{\rho_1^{\nu_1}\rho_2^{\nu_2} }\;,
\end{equation}
with $\rho_1 = (\ell+p)^2$ and $\rho_2 = \ell^2-m^2$.
There are two master integrals, the tadpole $I(0,1)$ and the bubble $I(1,2)$.
As before, we normalize them so that they are dimensionless (up to
$(m^2)^{-\ep}$) and start at $\mathcal{O}(\ep^0)$. We choose the basis of
master integrals
\begin{equation}
 I_1 = \frac{\ep(1-\ep)}{m^2}I(0,1)\;, \qquad
 I_2 = \ep sI(1,2)\;.
\end{equation}
Note that $I_1$ is the same tadpole as in Appendix~\ref{app:decay}, so its
expansion can be taken from there.  For this basis we obtain the following
differential equations
\begin{equation}
 \frac{d}{dm^2}\vec{I} = \ep B_m \vec{I}\;, \qquad \frac{d}{ds}\vec{I} = \ep B_s \vec{I}\;,
\end{equation}
with
\begin{equation}
 B_m = \begin{pmatrix}
     - \frac{1}{m^2} & 0  \\
     - \frac{s}{m^2(s-m^2)} & \frac{2}{s-m^2} \\
 \end{pmatrix}\;, \qquad
 B_s = \begin{pmatrix}
     0 & 0  \\
    \frac{1}{s-m^2} & \frac{m^2+s}{s(m^2-s)}
 \end{pmatrix}\;.
\end{equation}
In contrast to the triangle, no square root appears and the only singular
points are $s=0$, $s=m^2$ (the threshold for producing the massless and the
massive particle) and $s\to\infty$. The system is already in canonical form
after partial fractioning and we can write the differential equation in $d\log$
form according to,
\begin{equation}
 d\vec{I} = \ep \sum_{i=1}^3 M_i d\log(\omega_i) \vec{I}\;,
\end{equation}
with $\vec{\omega} = \{m^2,s,s-m^2\}$ and
\begin{equation}
 M_1 = \begin{pmatrix}-1 & 0 \\ -1 & 0 \end{pmatrix}\;, \qquad
 M_2 = \begin{pmatrix}0 & 0 \\ 0 & 1 \end{pmatrix}\;, \qquad
 M_3 = \begin{pmatrix} 0 & 0 \\ 1 & -2 \end{pmatrix}\;.
\end{equation}
%

\subsection{Bubble Integral}
For $I_2$ we write
\begin{equation}
 I_2(s,m^2) = I_2^{(0)} + \ep I_2^{(1)}(s,m^2) + \ep^2 I_2^{(2)}(s,m^2) + \mathcal{O}(\ep^3)\;,
\end{equation}
As before, $I_2^{(0)}$ is a constant and at the first order in $\ep$ the
differential equations read
\begin{equation}
    \frac{dI_2^{(1)}}{dm^2} = \frac{s}{m^2(m^2-s)}I_1^{(0)} + \frac{2}{s-m^2}I_2^{(0)}\;, \quad
    \frac{dI_2^{(1)}}{ds} = \frac{1}{s-m^2}I_1^{(0)} + \frac{m^2+s}{(m^2-s)s}I_2^{(0)}\;.
\end{equation}
The solution of the first differential equation is given by
\begin{equation}
    I_2^{(1)} = - I_1^{(0)}\log(m^2) + \left(I_1^{(0)} - 2I_2^{(0)}\right)\log(m^2-s)  + g(s)\;.
\end{equation}
Plugging this into the second differential equation reveals
\begin{equation}
    g(s) = I_2^{(0)}\log(s) + \tilde{g}\;,
\end{equation}
and it remains to fix the two constants $I_2^{(0)}$ and $\tilde{g}$. As in Appendix~\ref{app:decay} 
the boundary point is taken at $s=0$, which is a regular point and therefore $I_2$ vanishies to all
orders in $\ep$. In this limit, we obtain
\begin{equation}
    \lim_{s\to 0} I_2^{(1)}  = -2I_2^{(0)}\log(m^2) + I_2^{(0)}\log(s) + \tilde{g}\;,
\end{equation}
and where finiteness for $s\to 0$ requires $I_2^{(0)} =0$. The vanishing of $I_2$ to all orders in that limit finally determines as well $\tilde{g}=0$. Therefore,
\begin{equation}
 I_2 = \frac{i}{(4\pi)^2}\ep \log\left(\frac{m^2-s}{m^2}\right) + \mathcal{O}(\ep^2)\;.
\end{equation}
For $s>m^2$ the logarithm is analytically continued with $s\to s+i0^+$ to $\log((m^2-s)/m^2) = \log((s-m^2)/m^2) - i\pi$.

\subsection{Higgs self-energy}
The loop diagram reads
\begin{equation}
\mathcal{A}(H\to H) = 4m \left(\frac{\mu^2 e^{\gamma_E}}{4\pi}\right)^\ep \int \frac{d^d\ell}{(2\pi)^d}
\frac{\ell^2+\ell\cdot p}{\rho_1\rho_2^2}\;.
\end{equation}
First we map this onto the integral family defined above by using
\begin{equation}
 \ell^2 = \rho_2 + m^2\;, \qquad \ell\cdot p = \frac{1}{2}(\rho_1-\rho_2-m^2-s)\;.
\end{equation}
Using IBPs we obtain the following result for the amplitude
\begin{equation}
\begin{split}
\mathcal{A}(H\to H) &= 2m\left[I(0,2) + I(1,1) + (m^2-s)I(1,2)\right]\\
 &=\frac{4m(1-\ep)}{1-2\ep}\left[ \frac{I_1(m^2)}{\ep} + \frac{(m^2-s)I_2(s,m^2)}{\ep s}\right] \\
 &= \frac{4im}{(4\pi)^2}\bigg[\frac{1}{\ep} + 1 - \log\frac{m^2}{\mu^2} + \frac{m^2-s}{s}\log\frac{m^2-s}{m^2}\bigg] + \mathcal{O}(\ep)\;.
\end{split}
\end{equation}

\end{document}